\documentclass[10pt, a4paper, twocolumn]{article}
\usepackage[a4paper, total={6.5in, 9.5in}]{geometry}
\usepackage{amssymb}
\usepackage{amsmath}
\usepackage{mathtools}
\usepackage{xurl}
\usepackage{natbib}
\usepackage{abstract}
\usepackage{authblk}
\usepackage{color}
\usepackage{xcolor}
\usepackage[normalem]{ulem}
\usepackage[labelfont=bf]{caption}

\usepackage{lipsum}
\usepackage{graphicx}
\usepackage{hyperref}
\hypersetup{colorlinks=false, urlcolor=blue, linkcolor=blue, citecolor=blue}
\usepackage[switch]{lineno} 
\usepackage{booktabs}

\title{Electromechanics based on inductive coupling in a DC-SQUID with highly transparent Josephson junctions } 
\author[1]{T. Cubaynes}
\author[2]{S. Klingel}
\author[2]{T. Althuon}
\author[2]{C. Sürgers}
\author[1,2]{W. Wernsdorfer}
\affil[1]{IQMT, Karlsruhe Institute of Technology, Kaiserstr. 12, 76131 Karlsruhe, Germany}
\affil[2]{PHI, Karlsruhe Institute of Technology, Kaiserstr. 12, 76131 Karlsruhe, Germany}

\begin{document}
%\linenumbers

\twocolumn[
\begin{@twocolumnfalse}
\maketitle

%OLD
%Cavity optomechanics and electromechanics are powerful platforms to control state of light and matter. In order to realize coherent state transfer between the electromagnetic and the mechanical part, without sacrificing the intrinsic nonlinearity of the radiation pressure coupling, the single-photon strong-coupling regime is a prerequisite. Recently, a novel coupling mechanism based on the mechanical modulation of the magnetic flux in DC-SQUID have reached unprecedented large coupling values. It appears even more promising o reach the strong coupling regime when applied to carbon nanotube mechanical resonator. Here we propose an electromechanical platform based on inductive coupling with a carbon nanomechanical resonator embedded in a transmission line resonator. We show that in addition to the flux-mediated coupling another type of coupling emerge which characteristic of suspended S-Sm-S Josephson junction. We show that with the combination of the two coupling component the single phonon strong coupling regime can readily be reached in such platform. Finally, by applying Schrödinger cat-state generation protocol based on reservoir engineer, we show that can be applied to this platform.

 Cavity optomechanical and electromechanical systems provide powerful platforms for controlling the quantum states of mechanical resonators. The preparation of arbitrary mechanical quantum states, however, requires a source of nonlinearity that enables individual mechanical energy levels to be resolved and manipulated. This is commonly achieved by coupling the resonator to an additional nonlinear element, at the cost of increased device complexity and additional dissipation. An alternative approach is to exploit the intrinsic nonlinearity of the photon-phonon interaction itself, which requires reaching the single-photon strong-coupling regime. Here, we propose an electromechanical platform using an inductive coupling between a carbon nanotube (CNT) nanomechanical resonator and a superconducting transmission-line resonator. We show that, in addition to flux-mediated coupling, an additional coupling channel emerges, characteristic of suspended superconductor-normal-superconductor (SNS) Josephson junctions. We show that the single-photon strong-coupling regime is within reach using parameter values already achieved in previous experiments. Finally, we outline how reservoir-engineering protocols for generating mechanical Schrödinger cat states can be implemented in this platform. 
 
 %providing a promising route toward probing fundamental decoherence mechanisms, including gravity-induced decoherence.

 %while preserving the intrinsic nonlinearity of the photon-phonon interactions requires operation in the so-called single-photon strong-coupling regime. 
% Recently, novel coupling schemes based on mechanical modulation of magnetic flux in Superconducting QUantum Interference Device (SQUID) have demonstrated exceptionally large electromechanical coupling strengths. These approaches become even more promising when applied to carbon nanotube (CNT) mechanical resonators due to their low mass and high zero-point motion.

% By applying flux-mediatec photon-phonon coupling to ...

\vspace{5mm}
\end{@twocolumnfalse}]

The fields of cavity optomechanics and electromechanics have undergone remarkable progress over the past two decades \cite{aspelmeyer2014cavity}. This progress has enabled unprecedented control over the quantum state of mechanical resonators, leading to milestones such as ground-state cooling \cite{teufel2011sideband, chan2011laser, o2010quantum}, the generation of nonclassical mechanical states \cite{wollman2015quantum, sletten2019resolving, yang2024mechanical, chu2018creation, hofheinz2008generation, hofheinz2009synthesizing}, entanglement between distinct mechanical resonators \cite{ockeloen2018stabilized, kotler2021direct, wollack2022quantum}, and, more recently, the realization of mechanical Schrödinger cat states \cite{bild2023schrodinger}.

In order to generate arbitrary quantum states one needs to be able to address energy levels individually. To this end, a source of nonlinearity is needed to produce the necessary anharmonicity. In most experimental platforms, this nonlinearity is introduced through an auxiliary nonlinear element, such as a superconducting qubit \cite{lahaye2009nanomechanical, viennot2018phonon, arrangoiz2019resolving, yang2024mechanical} or via single-electron tunneling \cite{samanta2023nonlinear}. While highly successful, these approaches increase the complexity of the system and introduce additional decoherence channels.

An alternative approach is to directly exploit the intrinsic nonlinearity of the photon–phonon interaction, rather than relying on an additional nonlinear element. Recent theoretical work \cite{hauer2023nonlinear} has shown that reservoir engineering can harness this nonlinearity to generate non-Gaussian mechanical states, including Schrödinger cat states, in the single-photon strong-coupling regime ($g_0/\kappa > 1$), without requiring the effective Kerr shift to be spectrally resolved \cite{rabl2011photon}. Nevertheless, achieving single-photon strong coupling remains experimentally challenging.

%HEREEEEE
%For the intrinsic nonlinearity to be significant, one has to reach the single photon strong coupling regime \cite{aspelmeyer2014cavity, hauer2023nonlinear}.

% Because reaching the single photon strong coupling regime is experimentally challenging, the intrinsic nonlinearity of the photon-phonon interaction has so far seen little direct experimental exploitation.

Recently, a flux-mediated inductive coupling mechanism has emerged as a promising avenue for substantially enhancing the single-photon coupling strength beyond what is achievable with conventional capacitive schemes \cite{teufel2011circuit, reed2017faithful}. In this approach, the mechanical motion modulates the magnetic flux threading a DC-SQUID, thereby producing a displacement-dependent inductance and a strong photon-phonon interaction \cite{blencowe2007quantum, buks2007displacement, nation2016ultrastrong, shevchuk2017strong}. Experiments based on this principle have demonstrated coupling strengths exceeding the kilohertz range \cite{rodrigues2019coupling, schmidt2020sideband, bera2021large, bera2024single}.

\begin{figure}[!ht]
\includegraphics[width=0.48\textwidth]{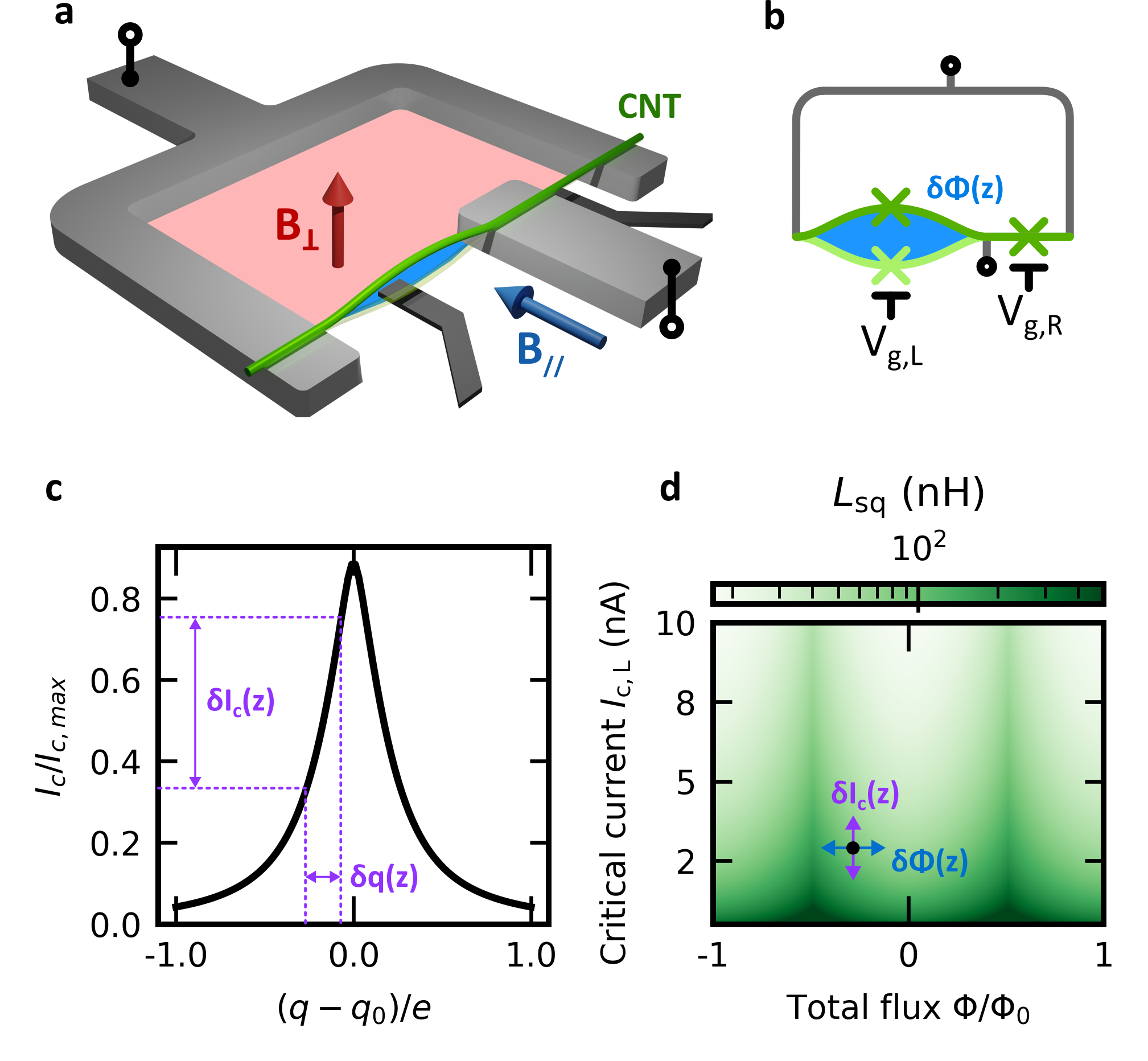}
\caption{\textbf{Inductive coupling in a suspended carbon nanotube DC-SQUID}.
\textbf{a.} Schematic of a DC-SQUID based on a suspended CNT (in green). The red and blue areas represent the surfaces threaded by the magnetic fields $B_{\perp}$ and $B_{\parallel}$ respectively.
\textbf{b.} Circuit representation of the DC SQUID, consisting of a long, mechanically compliant Josephson junction (left junction) and a second Josephson junction (right junction). The dynamics of the latter do not play a role in the present analysis. The critical current of both junctions can be tuned via gate voltages $V_\mathrm{g,L}$, and $V_\mathrm{g,R}$. $\delta \Phi (z)$ is the variation of magnetic flux due to the motion of the nanotube.
\textbf{c.} Critical current of a single Josephson junction originating from resonant tunneling through a quantum dot level \cite{beenakker1992resonant}, as a function of the occupation of the quantum dot. More details on the assumption and the chosen parameters are given in Supplementary sections 3 and 4. The modulation of the quantum dot charge $\delta q(z)$ caused by the nanotube motion, results in a critical current modulation $\delta I_c(z)$.
\textbf{d.} Inductance of a DC-SQUID as a function of the magnetic flux and the critical current of the junctions.  Here we considered the junction transparencies of $\tau=0.95$, a reduced length of $l = L/\xi*=0.4$ and a critical current asymmetry of $A= I_\mathrm{c,R} / I_\mathrm{c,L}=0.95$.  For better visibility, inductance values are truncated at $500\,$nH. The flux and the charge mediated modulation of the inductance are represented with blue and purple arrows.
}
\label{fig:1}
\end{figure}

CNT mechanical resonators \cite{huttel2009carbon, steele2009strong, lassagne2009coupling, chaste2012nanomechanical, laird2012high, moser2014nanotube} constitute a particularly attractive platform for further advancing this approach. Owing to their exceptionally small mass and correspondingly large zero-point motion, combined with the low critical currents achievable in nanotube-based Josephson devices \cite{jarillo2006quantum, cleuziou2006carbon, schneider2012coupling, kaikkonen2020suspended}, they are expected to provide a significant enhancement of the flux-mediated coupling strength \cite{schneider2012coupling,khosla2018displacemon}.  In addition, a novel type of inductive coupling is available with suspended carbon nanotube Josephson junctions. This coupling exploits the gate tunability of the junction's critical current, which for a suspended junction can translate into a large electromechanical coupling strength.

% harnessing the intrinsic nonlinearity of the radiation-pressure interaction

In this work, we propose a cavity-electromechanical architecture capable of reaching the single-photon strong coupling regime with experimentally realistic parameters. The proposed device consists of a suspended CNT integrated into a SQUID that is embedded in a superconducting transmission-line resonator. A distinctive feature of such CNT-SQUIDs is that the mechanical resonator itself also forms the Josephson junctions of the device. We show that this leads to two important consequences. The first is the emergence of an additional inductive coupling, namely a charge-mediated coupling \cite{padurariu2012effect}. The second is that the Josephson junctions of the DC-SQUID naturally operate  beyond the short-junction  regime, leading to a strong reduction of the Josephson nonlinearity \cite{fatemi2025nonlinearity}, which will prove useful in this specific context.

Finally, we demonstrate the feasibility of mechanical Schrödinger cat-state generation based on reservoir engineering \cite{leghtas2015confining, lescanne2020exponential, hauer2023nonlinear}.

\subsection*{Inductive electromechanics with a CNT-SQUID}
\label{sec.1}

The goal is here to define a circuit element whose inductance depends on the displacement of a mechanical resonator. By integrating such a displacement-dependent inductance in a superconducting resonant LC-circuit, one therefore engineers an inductive coupling between photons in the resonant electrical circuit and phonons in the mechanical resonator. 

One candidate to fulfill this goal is the DC-SQUID. This device is composed of a superconducting loop interrupted by two Josephson junctions, and it is commonly used for its large magnetic flux sensitivity which is visible in the expression of its inductance: $L_{\mathrm{sq}} (\Phi) = \Phi_0 / \big(4 \pi I_c |\cos({\pi \frac{ \Phi}{ \Phi_0}})|\big)$, where $\Phi_0 = h/2e$ is the flux quantum, $I_c$ is the critical current of a single Josephson junction, and $\Phi$ is the magnetic flux threading the loop.  For simplicity, here we have assumed Josephson junctions with sinusoidal current phase relation.  This extreme flux sensitivity can be utilized for mechanical motion detection. Indeed, by incorporating a mechanical resonator in the device such that the area of the superconducting loop is modulated by the mechanical motion, one can therefore realize a displacement-dependent inductance \cite{blencowe2007quantum, buks2007displacement, nation2008quantum, nation2016ultrastrong}. In the context of electromechanical experiments this coupling mechanism is commonly called flux-mediated coupling.

%expression of the flux ??

%One candidate to fulfill this goal is a DC-SQUID (Superconducting QUantum Interference Devices) 
%whose one part of the superconducting loop is made out of a mechanical resonator.
%which is composed of a superconducting loop interrupted by two Josephson junctions.
%Supercurrent Interferences between the two branches of the superconducting loop, leas to an inductance which depends on the magnetic flux threaing the loop: $L_{\mathrm{sq}} (\Phi) = \frac{\phi_0}{I_c |\cos({\frac{\Phi}{2\phi_0}})|}$. Where $I_c$ is the critical current of one Josephson junction, and $\Phi =\vec{B}.\vec{S}_{\mathrm{sq}} $ is the magnetic flux.

Here, we focus on the case of a CNT-SQUID as schematized in Fig.\ref{fig:1}.a, in which the two Josephson junctions of the SQUID are formed within a single nanotube (see Fig.\ref{fig:1}.b). We restrict the analysis to the fundamental out-of-plane bending mode of one of the two junctions (as shown in Fig.\ref{fig:1}.a). In this configuration, the magnetic flux through the superconducting loop has two contributions and reads: $\Phi(z) =B_{\perp}S_{\mathrm{sq}} + \delta \Phi(z) $ with $\delta \Phi (z) = B_{\parallel} \gamma l_{\mathrm{CNT}} z$ \cite{shevchuk2017strong, khosla2018displacemon, rodrigues2019coupling}. Here $S_{\mathrm{sq}}$ is the in-plane area of the SQUID, $\gamma$ is a geometric modeshape prefactor, $l_{\mathrm{CNT}}$ is the length of the mechanical resonator, and $z$ is the midpoint displacement of the nanotube. Both magnetic field directions affect the mechanical sensitivity. $B_{\perp}$ sets the flux sensitivity of the DC-SQUID, while $B_{\parallel}$ sets the transduction factor from mechanical displacement $z$ to magnetic flux.

%The two sections of the carbon nanotube constituting the Josephson junctions are suspended and behave as mechanical bending resonators. In the following we consider only the fundamental mechanical bending mode of one of the two junctions of the SQUID which will constitute the mechanical part of the electromechanical system.

One particularity of this device is that the Josephson junctions and the mechanical resonator are physically the same object. As a consequence, the mechanical motion directly affects the Josephson junction properties. Indeed, the critical current of an SNS Josephson junction based on a CNT depends on the charge in the nanotube \cite{padurariu2012effect}: $I_{\mathrm{c}}(q)$, where $q=C_\mathrm{g}V_\mathrm{g}$, with $C_\mathrm{g}$ the capacitance between the carbon nanotube and a gate electrode and $V_\mathrm{g}$ the associated gate voltage (Fig.\ref{fig:1}.b). This charge sensitivity can originate from weak Coulomb blockade, Fabry-Pérot interference, or resonant cotunneling processes such as the Kondo effect in quantum dots. Fig.\ref{fig:1}.c shows $I_{\mathrm{c}}(q)$ for the case of resonant tunneling through a quantum dot \cite{beenakker1992resonant} (see Supplementary section 4 for the corresponding expression). The motion of the nanotube modulates the gate capacitance $C_\mathrm{g}$, leading to a displacement-dependent charge variation $\delta q(z)$. As a result, the critical current becomes mechanically tunable through the dependence $I_{\mathrm c}[q(z)]$. In the following, we refer to this interaction mechanism as the charge-mediated coupling. This mechanism provides an additional coupling channel, in parallel to the more common flux-mediated coupling described above and explored in other platforms \cite{rodrigues2019coupling, schmidt2020sideband, bera2021large}. One advantage of charge-mediated coupling over flux-mediated coupling is the fast tuning of the coupling strength using gate-voltage pulses. This opens the possibility for quantum state transfer on demand \cite{hofheinz2008generation, hofheinz2009synthesizing}, pulsed side-band  techniques  \cite{vanner2011pulsed}, or using the mechanical resonator as a quantum memory \cite{bozkurt2025mechanical, hann2019hardware, pechal2019superconducting} among other possible experiments.

We now consider the total SQUID.  In the proposed platform, the Josephson junctions are formed within sections of the carbon nanotube whose length $L$ is comparable to the induced superconducting coherence length in the nanotube $\xi^*$. This places the junctions in an intermediate regime in-between the long and the short junction regime. In addition, Josephson junctions based on a semiconductor routinely achieve transparencies exceeding $\tau>0.9$ \cite{kjaergaard2017transparent, huang2023observation, lee2015ultimately, wu2025ubiquitous}. Both of these features leads to non-sinusoidal current phase relation (CPR) of the individual junctions and therefore of the total SQUID, $I_\mathrm{sq}(\theta)$ with $\theta$ the average junction phase. From the CPR of the SQUID one can derive the SQUID Josephson inductance (details in Supplementary Note 1):

%Therefore, in order to accurately estimate the critical current and the inductance of the SQUID, we derive the CPR of the two junctions using the model in ref.\cite{fatemi2025nonlinearity}.
\begin{equation}
    L_{\mathrm{sq}} (q, \Phi) = \frac{\Phi_0}{2\pi} \left[\left.\frac{\partial I_{\mathrm{sq}}(\theta,q,\Phi)}{\partial\theta} \right|_{\theta_{\mathrm{eq}}}\right]^{-1}
\end{equation}
In Fig.\ref{fig:1}.d, the SQUID Josephson inductance $L_{\mathrm{sq}} (q, \Phi)$ is shown.
%$I_{\mathrm{sq}}(\theta,q,\Phi)$ inherit its $q$-dependence from the individual junction CPR.

%with $I_{\mathrm{c,sq}}(z) = I_{\mathrm{c,R}} + I_{\mathrm{c,L}}  + \delta I_{\mathrm{c,L}}[q(z)]$.

% L_{\mathrm{sq}} (q, \Phi) =\frac{\Phi_0}{ 2 \pi I_{\mathrm{c,sq}}(z)  \Big| \mathrm{cos} \big(   \frac{\pi \Phi(z)}{\Phi_0}   \big) \Big|}

 By integrating such an inductive element in a superconducting LC resonant circuit, one realizes an electromechanical system in which the mechanical oscillation of the nanotube modulates the energy of the photons in the resonant circuit. For small oscillations of the nanotube, this coupling can be captured by the radiation-pressure interaction Hamiltonian \cite{blencowe2007quantum, buks2007displacement, nation2008quantum, nation2016ultrastrong, shevchuk2017strong}: 
\begin{equation}
    \hat{H}_{\mathrm{int}} = \hbar g_{0} \hat{a}^{\dagger} \hat{a} (\hat{b}^{\dagger} + \hat{b})  
\end{equation}
where $g_{0}=\frac{\mathrm{d} \omega_{\mathrm{r}}}{\mathrm{d}z} z_{\mathrm{zpf}}$ is the single-photon coupling strength, $\frac{\omega_{\mathrm{r}}}{2\pi}$ is the resonant frequency of the superconducting circuit, and $z_{\mathrm{zpf}}$ is the zero-point fluctuation of motion. $\hat{a}$ ($\hat{a}^{\dagger}$) is the annihilation (creation) operator of photons in the transmission line resonator. $\hat{b}$ ($\hat{b}^{\dagger}$) is the annihilation (creation) operator of phonons in the mechanical resonator. The single-photon coupling strength $g_0$ can be decomposed into a flux-mediated and a charge-mediated contribution, $g_0 =g_{\mathrm{charge}} + g_{\mathrm{flux}} $. The charge-mediated contribution takes the form:
\begin{equation}
    g_{\mathrm{charge}} = \frac{\partial \omega_\mathrm{r}}{\partial I_{\mathrm{c,sq}}}        \frac{\partial I_{\mathrm{c,sq}}} {\partial q}        \frac{d C_\mathrm{g}}{d z}      V_\mathrm{g}       z_{\mathrm{zpf}} 
\end{equation}
where $I_{\mathrm{c,sq}}$ is the critical current of the SQUID. The flux-mediated coupling is given by:
\begin{equation}
    g_{\mathrm{flux}} = \frac{\partial \omega_r}{\partial \Phi} \gamma B_{\parallel} l_{\mathrm{CNT}} z_{\mathrm{zpf}}
\end{equation}
where $\Phi$ is the magnetic flux threading the superconducting loop, $\gamma$ is a geometric factor taking into account the mechanical mode shape, and $B_{\parallel}$ is the in-plane magnetic field as depicted in Fig.\ref{fig:1}.a.  Here, we consider that the two coupling terms add up which is not generally true. The sign of both couplings terms can be tuned in-situ, either by reversing the direction of $B_{\parallel}$ for the flux-mediated coupling or by changing the gate voltage $V_\mathrm{g}$ or $\frac{\partial I_{\mathrm{c,sq}}} {\partial q}$ for the charge-mediated coupling.

While most of the experimental realizations of such flux-mediated coupling rely on aluminum mechanical resonators (with the exception of Ref.\cite{zoepfl2020single}), carbon nanotubes constitute an especially attractive platform for inductive coupling schemes. There are three main reasons for the expected large inductive coupling. First, the extra charge-mediated coupling channel directly leads to higher total coupling strength and more tunability. Second, due to their low mass carbon nanotube mechanical resonators have a zero-point amplitude in the range of $z_{\mathrm{zpf}} = \sqrt{\frac{\hbar}{2 m \omega_\mathrm{m}}} \simeq$ 1-10$\,$pm \cite{samanta2023nonlinear, schneider2012coupling, noury2019layering}, which is about two orders of magnitude larger than for an aluminium nano-beam ($z_{\mathrm{zpf}} \simeq$ 30-50$\,$fm \cite{rodrigues2019coupling, schmidt2020sideband}). Third, the low critical current of nanotube Josephson junctions \cite{jarillo2006quantum, cleuziou2006carbon, schneider2012coupling, kaikkonen2020suspended} directly leads to high inductance values and therefore to a high flux-mediated coupling strength via the dependence on $\frac{\partial \omega_\mathrm{r}}{\partial \Phi}$.

%WIP make it less like a limitation but more like anharmonicty/noise sensitivity trade-off
This last point has important consequences on the working regime of CNT-based inductive electromechanics. Indeed, the critical current of a CNT-SQUID can be so low that the current corresponding to a single photon in the resonant circuit can be sufficient to make the SQUID switch into its resistive state. To address this issue, we propose to use a transmission line resonator as the resonant circuit. This architecture allows to change the location of the CNT-SQUID within the electromagnetic mode and enables operation at relatively high impedance (approximately $1\,\mathrm{k\Omega}$). These two features reduce the inductive participation ratio of the SQUID and, consequently, the photon-phonon coupling strength. Nevertheless, as we show below, a broad parameter space remains accessible, enabling operation in the strong-coupling regime while maintaining a sufficiently high critical photon number.

\subsection*{CNT-SQUID coupled to a transmission line resonator}
\label{sec.2}

\subsubsection*{Circuit overview}

We now consider the total circuit consisting of the CNT-SQUID integrated within a $\lambda/2$ transmission-line resonator of total length $L$, as presented in Fig.\ref{fig:2}.a. Using a transmission line resonator offers the possibility to displace the SQUID within the mode of the resonator allowing for a fine tuning of the participation ratio of the SQUID. The complexity of the total circuit considered here requires a deterministic integration of the nanotube and a fine control over its position within the circuit. The most commonly used deterministic technique is based on a dry mechanical transfer of the nanotube as the very last step of the nanofabrication \cite{wu2010one, muoth2012transfer, pei2012valley, waissman2013realization, cubaynes2020nanoassembly, althuon2024nano}. DC measurements of the carbon nanotube SQUID are essential to this dry transfer technique, and can prove useful for complementary characterization of the device, or as an extra tuning knob \cite{samanta2026probing}. For this purpose, the transmission-line resonator is terminated on both ends by RF-filters (represented as double LC filters in Fig.\ref{fig:2}.a) which allows for DC measurements of the SQUID while behaving as a ground connection in the microwave range.  Table \ref{table1} provides all of the main parameters of the electromechanical platform.

%Various technologies of on-chip RF filters have shown to be able to reach transmission as low as -60dB \cite{zhang2024high} in the GHz range. Thus, losses through the filters do not set a strong limitation on the quality factor. 

%This circuit integrates the two methods we want to implement to control the influence of the SQUID, namely the possibility to displace the SQUID along the cavity mode, which is described by the parameter $x_{SQ}$, and changing the impedance of the cavity $Z_0$. 

% Indeed, circuit fabrication based on a dry-transfer of the carbon nanotube typically require to drive DC current through the nanotube, in particular to perform current-annealing which is key to obtain transparent contacts required to the formation of Josephson junctions [REF]. 

%Finally, the free space around the SQUID provided by the transmission line architecture make the dry transfer of the carbon nanotube possible as well as extra local gating. This is not the case for lumped-element superconducting circuits such as standard Transmon designs.

%Finally, the 1D nature of the transmission line architecture provides space around the SQUID which is necessary for the dry transfer of the carbon nanotube as well as extra local gating. This is not the case for lumped-element superconducting circuits such as standard Transmon designs.

\subsubsection*{Influence of the SQUID position}
%In order to theoretically describe the device, in a first approach we ignore the mechanical degree of freedom of the nanotube. Thus, the circuit reduces to a Josephson element (here a DC-SQUID) embedded in a transmission-line resonator. Such a system has been widely studied in the past both...

Circuits consisting of a Josephson element embedded in a transmission-line resonator have been widely studied  both theoretically \cite{vijay2009invited, leib2012networks, nigg2012black, bourassa2012josephson}, and experimentally \cite{tancredi2013bifurcation, yamamoto2008flux, aumentado2020superconducting}. One specific application is the flux-mediated electromechanical platform based on a DC-SQUID \cite{rodrigues2019coupling, schmidt2020sideband, bera2021large}.

In all experimental realizations, the aluminum-based SQUID inductance $L_{\mathrm{sq}}$ is small, and its inductive participation ratio: $L_{\mathrm{sq}} / (L + L_{\mathrm{sq}}) \simeq 1 \, \% $ \cite{rodrigues2019coupling}. Therefore, the SQUID can be considered as only a weak perturbation of the resonator modes and its influence can be captured by a simple shift of the resonance frequency of the resonator, without significantly affecting the resonator mode-shape. For a CNT-SQUID, the situation is markedly different due to its naturally larger Josephson inductance ( $L_{\mathrm{sq,CNT}} \simeq 160\,$nH for two junctions with critical current $I_\mathrm{c}=2\, \mathrm{nA}$ compared to $60\,\mathrm{pH}$ for aluminum-based SQUID \cite{schmidt2020sideband} ). Consequently, a model that accounts for the resulting modification of the resonator mode profiles is required. In the following, we rely on the theoretical description given in Ref.\cite{bourassa2012josephson} which is valid for a wide range of nonlinearity values. 

\begin{figure}[!ht]
\includegraphics[width=0.48\textwidth]{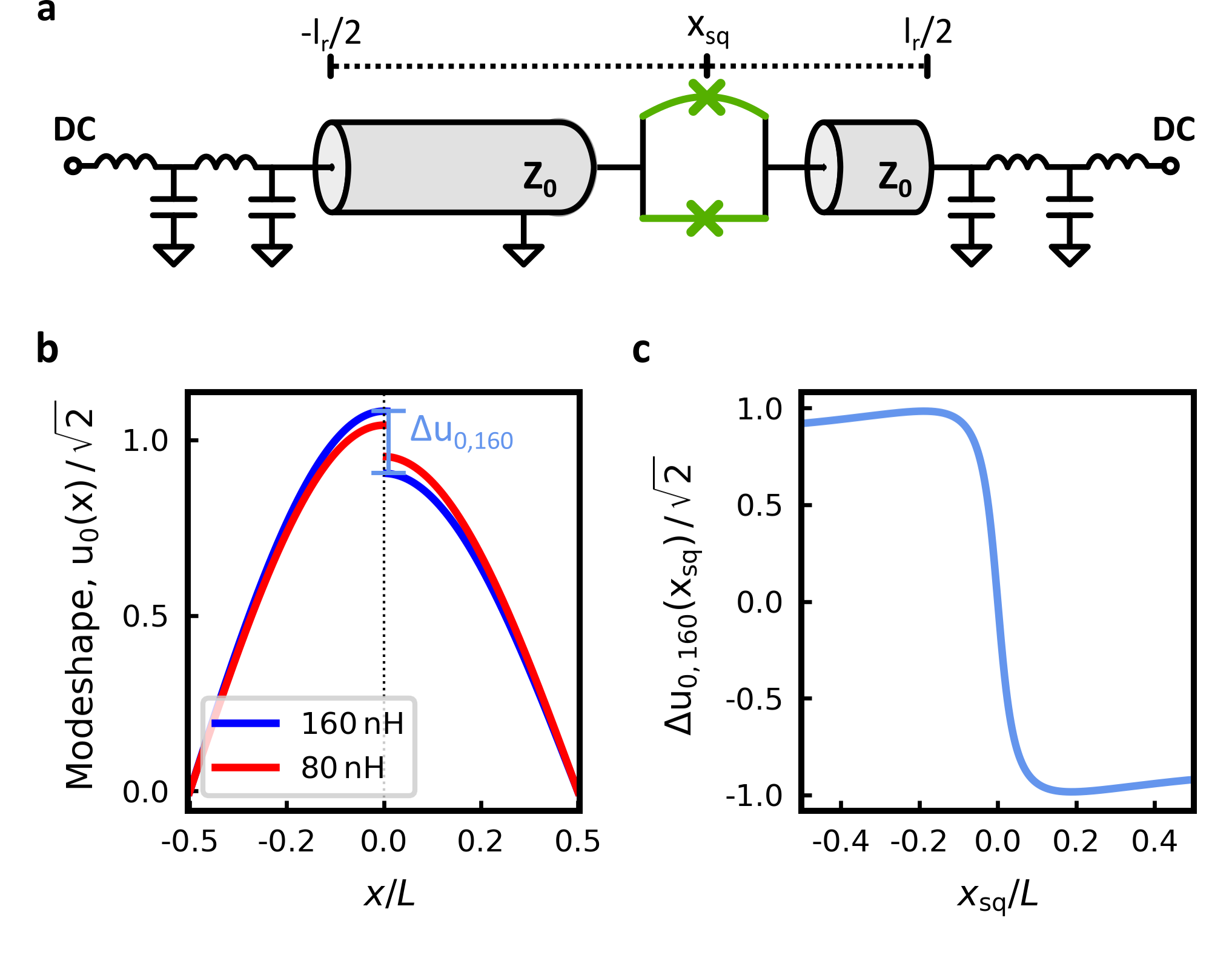}
\caption{\textbf{Distributed element architecture}
\textbf{a.} Circuit diagram of the transmission line resonator. The carbon nanotube SQUID is positioned at $x = x_{\mathrm{sq}}$ with respect to the center of the transmission-line resonator. Two double LC-filters are used to confine the mode in the transmission-line, while allowing DC signal to access the SQUID.
\textbf{b.} Mode-shapes of the transmission line fundamental mode in the flux representation with $x_{\mathrm{sq}}=0.015 \times \, l_\mathrm{res}/2$, and SQUID Josephson inductances $L_{\mathrm{sq}}=80 \,$nH and $L_{\mathrm{sq}}=160 \,$nH. 
\textbf{c.} Mode discontinuity $\Delta u_{0,160}$ of the fundamental mode for $L_{\mathrm{sq}}=160 \,$nH as a function of the position of the SQUID $x_{\mathrm{sq}}$.
}
\label{fig:2}
\end{figure}

In order to obtain the deformation of the mode-shape due to the presence of the CNT-SQUID, we first ignore the mechanical degree of freedom of the nanotube and the nonlinear part of the SQUID inductance, and we search for the transmission line fundamental mode-shape as a function of the position be decomposed in terms of normal modes and the inductance of the SQUID. To this end, one considers the total resonator field in the flux representation $ \psi (x,t)= \int_{-\infty}^{t} V(x,t')dt'$ with $V(x,t)$ the voltage in the transmission line. This field can be decomposed in terms of normal modes \mbox{$ \psi (x,t) = \Sigma_\mathrm{m} \psi_\mathrm{m}(t) u_\mathrm{m}(x)$}, with $u_\mathrm{m}(x)$ the mode-shape of the $m$ harmonics. By solving the Euler-Lagrange equation of motion for the resonator field (see Supplementary section 2.1), one obtains a transcendental equation on the wave-vector for each mode $k_\mathrm{m}$ which is then solved numerically. In the following, we consider only the fundamental mode and omit the subscript 0 for simplicity.

The mode-shape of the fundamental mode $u(x)$ is shown in Fig.\ref{fig:2}.b for two different SQUID inductance values. When the SQUID is located in a region where the mode-shape has a finite slope (for example at $x_{\mathrm{sq}} = 0.2 L$), it is current-biased, which leads to a discontinuity of the resonator field at the position of the SQUID $x = x_{\mathrm{sq}}$. In the following, we use the notation introduced in Ref.\cite{bourassa2012josephson} for the mode-shape discontinuity $\Delta u = u(x_{\mathrm{sq}}^+) - u(x_{\mathrm{sq}}^-)$. Such a modification of the resonator mode shape depends on both the SQUID inductance and its position along the resonator (see Fig.\ref{fig:2}c), and has a strong impact on the interaction between the SQUID and the resonator modes. In particular, it determines the SQUID's inductive participation ratio, a key parameter of this inductive electromechanical platform.

%The discontinuity renormalize:
%    - the resonance frequency
%    - and conseqently the critical photon number 
%    - as well as a reduction of the resonance frequency
%    - and the amount of nonlinearity introduced by the SQUID (K11)
%    - Photon-phonon coupling

% Influence of the SQUID linear inductance over the fundamental mode of the resonator.

%HHH mention this approximation in the next paragraph:
% - a low power driving meaning that linear two photon processes can be ignore
% - K << w1 - w2 ie no population on the other modes
% - small phase fluctuation ==> restrict to low order nonlinear terms of SQUID potential

\begin{figure}[!ht]
\includegraphics[width=\columnwidth]{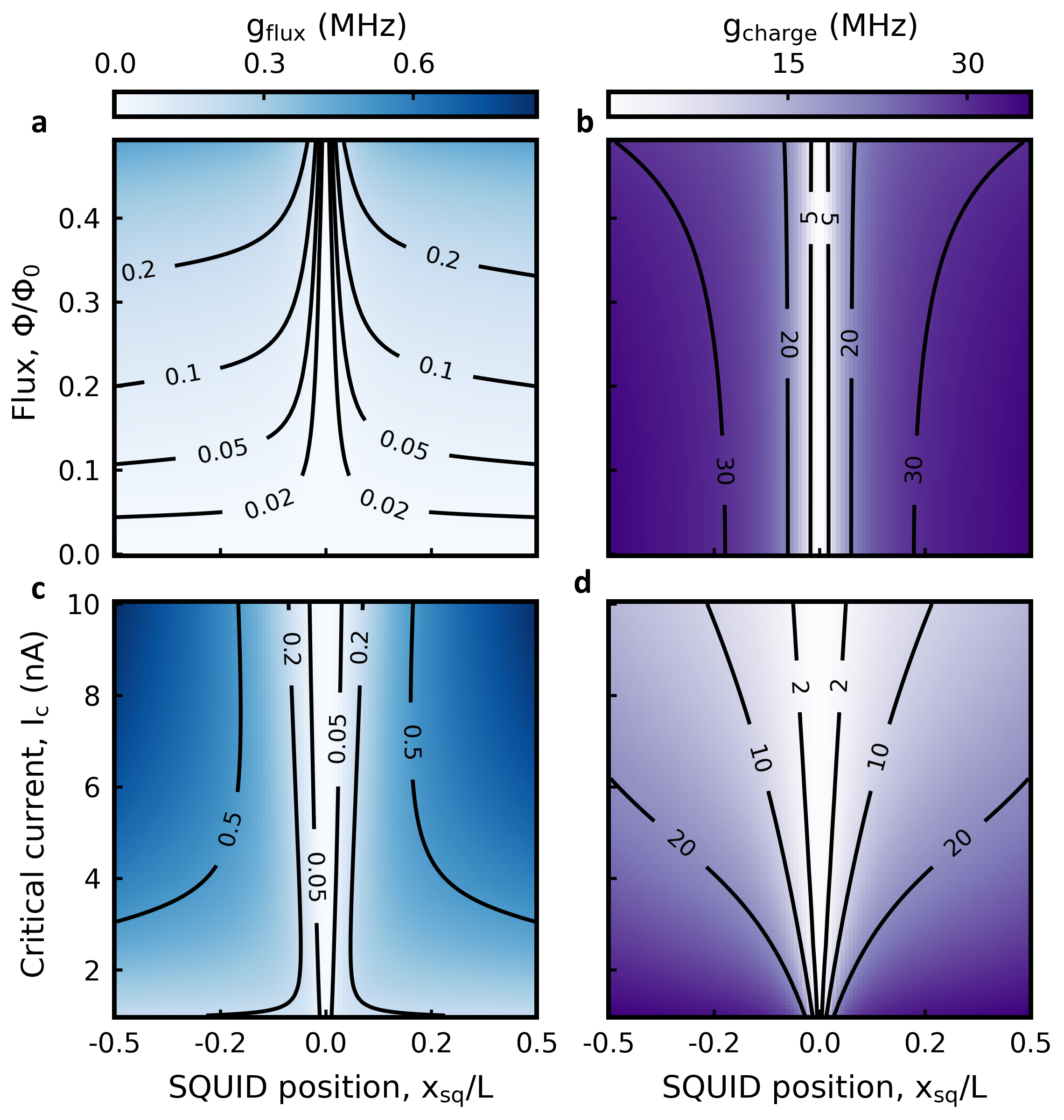}
\caption{\textbf{Flux and charge mediated couplings.}
\textbf{a., c.} Flux and \textbf{b., d.} charge mediated single photon coupling as a function of the SQUID position $x_\mathrm{sq}$, magnetic flux $\Phi/\Phi_0$ (for \textbf{a.} and \textbf{b.}), and single junction critical current $I_\mathrm{c}$ (\textbf{c.} and \textbf{d.}).  The used parameter are summarized in Table \ref{table1}. The choice of the parameters is justified in Supplementary section 3.}
\label{fig:3}
\end{figure}

\subsubsection*{Flux and charge mediated couplings}

%We now consider the mechanical degree of freedom, and focus only on the fundamental bending mode (of frequency $\omega_m / 2 \pi$) of one of the two suspended sections of the carbon nanotube. Such assumption is justify by the possibility to tune independently the resonance frequency of both resonators ex situ by using different suspension length or in situ via local gate voltages. This way three-wave mixing or higher order coupling involving the two mechanical resonators can be safely neglected. 
By re-including the mechanical degree of freedom of the nanotube in the description, the system can be modeled with the Hamiltonian of a harmonic oscillator (mechanical resonator) coupled to an anharmonic oscillator (transmission-line resonator) via a radiation-pressure-type interaction:

\begin{equation}
    \hat{H} = \hbar \omega_r \hat{a}^{\dagger} \hat{a}   +   \hbar \omega_m \hat{b}^{\dagger} \hat{b}   -   \hbar K_{11}(\hat{a}^{\dagger} \hat{a})^2   +   \hbar g_0 \hat{a}^{\dagger} \hat{a} (\hat{b}^{\dagger} + \hat{b})
\end{equation}

The cavity resonance frequency $\omega_\mathrm{r} = k \nu$, where $k$ is the wave-vector of the fundamental mode of the resonator which was obtained numerically, $\nu = \frac{1}{\sqrt{L'C'}}$ is the group velocity in the transmission line, and $L'$ and $C'$ are the inductance and the capacitance per unit length of the transmission line, respectively. $K_{11}$ is the self-Kerr coefficient produced by the nonlinearity of the SQUID Josephson inductance. In Fig.\ref{fig:3}, the electromechanical coupling $g_{\mathrm{flux}}$, and $g_{\mathrm{charge}}$ are presented as a function of the SQUID position $x_\mathrm{sq}$, the magnetic flux $\phi$, and the critical current $I_c$.

The parameters used in Fig.\ref{fig:3} are summarized in Table \ref{table1}. While the flux-mediated coupling approaches the MHz range, the charge-mediated coupling reaches values beyond 10 MHz for experimentally accessible carbon nanotube SQUID parameters (see Supplementary section 3). Compared with state-of-the-art aluminum nanobeam electromechanical systems \cite{rodrigues2019coupling,schmidt2020sideband,bera2021large,bera2024single}, these values represent an enhancement of approximately two orders of magnitude for the flux-mediated coupling and four orders of magnitude for the charge-mediated coupling.

For the flux-mediated coupling, this enhancement arises primarily from the larger zero-point displacement of carbon nanotube bending modes, which is $\sim 1$–$10\,\mathrm{pm}$ \cite{noury2019layering}, compared with $\sim 10$–$50\,\mathrm{fm}$ in aluminum nanobeam devices \cite{rodrigues2019coupling}, a difference of approximately two orders of magnitude. Moreover, the use of superconductors such as Niobium \cite{annabi2024josephson} or Molybdenum-Rhenium alloy \cite{schneider2012coupling} to form carbon nanotube Josephson junctions provides greater resilience to in-plane magnetic fields ($\sim 0.1$–$1\,\mathrm{T}$ \cite{schneider2012coupling}, compared with $\sim 10$–$30\,\mathrm{mT}$ for aluminum-based devices \cite{rodrigues2019coupling,bera2024single}).

However, this enhancement of the flux-mediated coupling is limited by the shorter mechanical resonator length (about $1\,\mu\mathrm{m}$ for carbon nanotubes \cite{schneider2012coupling}, compared with a few tens of micrometers for aluminum nanobeams [\cite{rodrigues2019coupling, schmidt2020sideband}) and the weaker flux dependence of DC-SQUIDs based on Josephson junctions with non-sinusoidal current–phase relations (see Supplementary Note 1.5). Another characteristic of carbon nanotube Josephson junctions is their low critical current, typically a few nA. As discussed below, this low critical current imposes limitations on the platform's usability.

%Finally, the low critical current of carbon nanotube junctions leads to a large inductive participation ratio which results in an increased electromechanical coupling. Nevertheless, as discussed below, this low critical current also imposes significant limitations on the platform's usability.

%The low critical current of carbon nanotube SQUID leads to large inductive participation ratio...
%The coupling also benefits from the higher inductive participation ratio of the carbon nanotube SQUID (about $1\%$ in Ref.\cite{rodrigues2019coupling} with respect to $\sim 10\%$ in the present work). 

%is more or less compensated by the shorter length of the mechanical resonator ($\sim 1\,\mu$m for CNT resonator, with respect to $\sim 50\,\mu$m for al-beam resonator).

%This enhancement originates primarily from the larger zero-point motion of carbon nanotube bending modes (from $\sim 10-50\,$fm \cite{rodrigues2019coupling} to $\sim 1-10\,$pm \cite{noury2019layering}) which account for a factor $\sim \times 100$, and the higher inductive participation ratio of the carbon nanotube SQUID (up to $\sim 10\%$ in the present work). Concerning the flux-mediated coupling the stronger resilience to the in-plane magnetic field of Niobium with respect to aluminum is also helping (from $\sim 10-30\,$mT \cite{rodrigues2019coupling, bera2024single} to $\sim 0.1 - 1\,$T \cite{schneider2012coupling}).

\begin{table*}[htbp]
\centering

\begin{tabular}{llll}
\toprule
 & Parameter & Value & Comments \\
\midrule
Circuit & Resonator length &  $l_\mathrm{r} = 3.5\,\mathrm{mm}$ & \\
        & Resonator impedance & $Z_0 = 1\,\mathrm{k\Omega}$ & \\
        & Bare resonance frequency & $\omega_\mathrm{r} /2 \pi = 2.4 \, \mathrm{GHz} $ & \\
        & Total capacitance & $ C_\Sigma = 1/( Z_0 \omega_\mathrm{r}) = 66.3 \, \mathrm{fF} $ & \\
        & Relaxation rate & $\kappa/ 2 \pi = 100\, \mathrm{kHz}$ & \\
Mechanics & Mechanical resonance frequency & $\omega_\mathrm{m} /2 \pi = 35 \, \mathrm{MHz} $ & \\
          & Mechanical relaxation rate &  $\gamma_\mathrm{m} = 17 \, \mathrm{Hz}$ & \\
          & Carbon nanotube length &  $l_\mathrm{cnt} = 1 \, \mathrm{\mu m}$ & \\
          & Zero-point motion amplitude &  $z_\mathrm{zpf} = 6.7 \, \mathrm{pm}$ & \\
DC-SQUID & Left junction critical current & $I_\mathrm{c,L} = 2 \, \mathrm{nA} $ & when fixed \\
         & Junction transparency &  $\tau = 0.95 $ & \\
         & Junctions asymmetry & $A= I_\mathrm{c,R} / I_\mathrm{c,L}=0.95$ & \\
         & SQUID flux & $\Phi / \Phi_0 = 0.4$ & when $g_\mathrm{flux} \neq 0$ \\
         & In-plane magnetic field & $B_\parallel = 1 \, \mathrm{T} $ & \\
         & Induced superconducting gap &  $\Delta^* = 200 \, \mathrm{\mu e V}$ & \\
\bottomrule
\end{tabular}
\caption{Electromechanical platform parameters. The values are derived from different experimental realizations (see supplementary Note 3).}
\label{table1}
\end{table*}

\subsubsection*{Critical photon number}

\begin{figure*}[!ht]
\begin{center}
    
\includegraphics[width=0.9\textwidth]{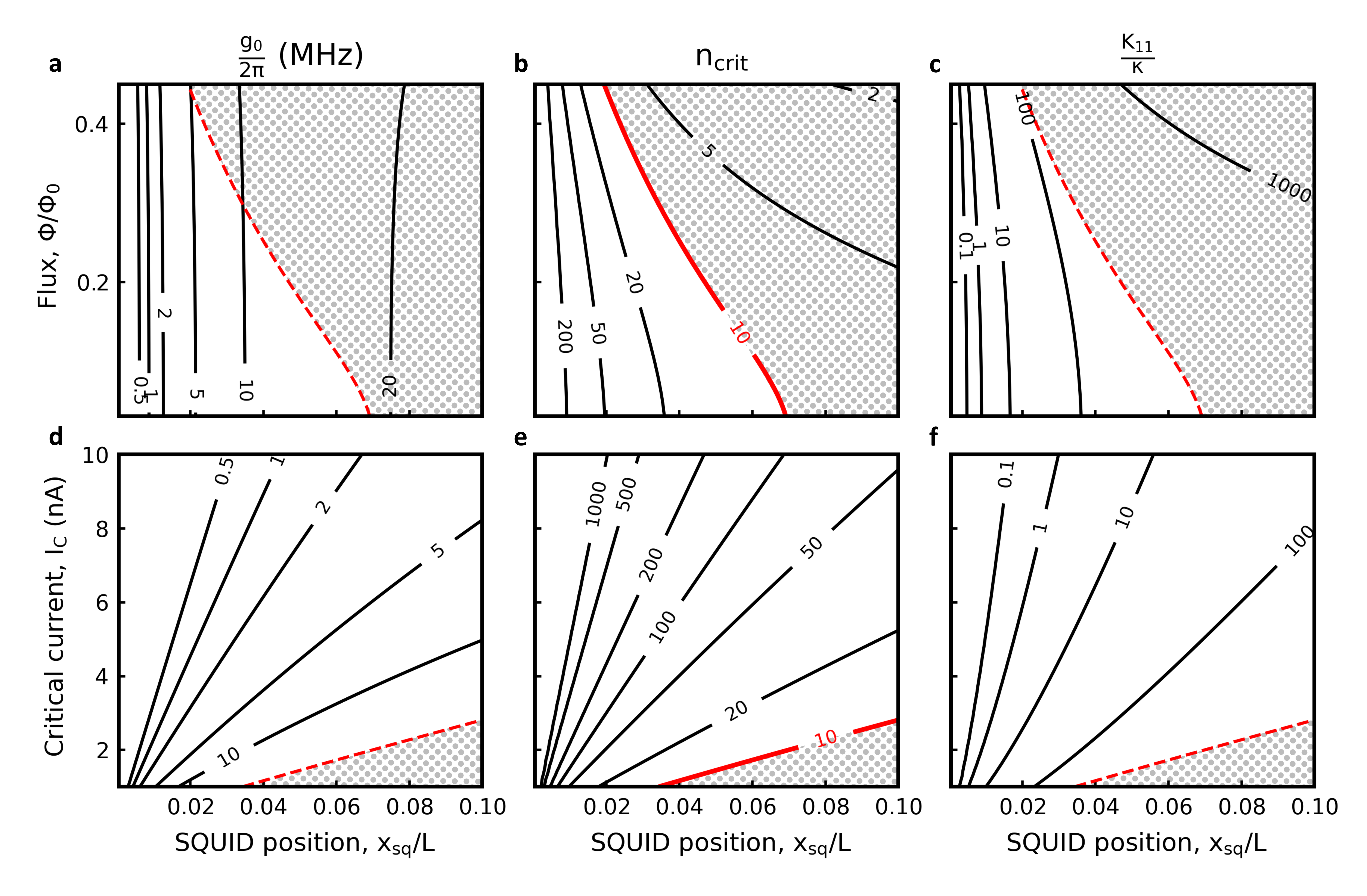}
\caption{\textbf{Working regime of the electromechanics platform.}
The single-photon coupling strength (\textbf{a,d}), the critical photon number (\textbf{b,e}), and the suppressed self-Kerr nonlinearity (\textbf{c,f}) are plotted as functions of $\Phi$ and $x_\mathrm{sq}$ (top row) and of $I_\mathrm{c}$ and $x_\mathrm{sq}$ (bottom row). For the $\Phi - x_{\mathrm{sq}}$ maps, the critical current is set to $ I_\mathrm{c} = 2\, \mathrm{nA}$, and for the $I_\mathrm{c}-x_{\mathrm{sq}}$ map, the flux is set to $\Phi = 0$. The contour corresponding to $n_\mathrm{crit}=10$ is shown in red in each of the colormaps. The dotted region corresponds to the excluded parameter-space where the criterion $n_\mathrm{crit} > 10$ is not fulfilled.
}
\label{fig:4}
\end{center}
\end{figure*}

While the low critical current of CNT Josephson junctions leads to high inductive participation ratios which enhance the photon–phonon coupling, it also restricts the accessible parameter space. Indeed, the zero-point current associated with a single resonator photon, $I_{\mathrm{zpf}}$, is typically on the order of a few nanoamperes. As a result, even a single photon may drive the SQUID into the resistive state. To mitigate this effect, we rely on two complementary design strategies. First, we employ a high-impedance transmission line resonator ($Z_0 \simeq 1\,\mathrm{k\Omega}$), which reduces the zero-point current according to ($I_{\mathrm{zpf}} \propto 1/\sqrt{Z_0}$). Second, by positioning the SQUID away from a current antinode, the local current amplitude experienced by the SQUID is further reduced.

To quantify the effect of both methods, we define a critical photon number above which the SQUID experiences a current exceeding its critical current, $n_{\mathrm{c}} = I_{\mathrm{c,sq}}^2  /  I_{\mathrm{zpf}}(x=x_{\mathrm{sq}})^2$   (derivation detailed in Supplementary section 2.2). We define the operating regime by requiring a critical photon number ($n_{\mathrm{c}} > 10$). This criterion ensures that the microwave resonator can support standard operations, including dispersive readout and weak driving. To identify a region of parameter space in which the platform can operate, one must also consider the self-Kerr nonlinearity introduced by the DC-SQUID.

%The two methods will also lead to a reduction of the inductive participation ratio of the SQUID and consequently the electromechanical coupling $g_0$  as well. 

\subsubsection*{$K_{11}$ nonlinearity with highly transparent junctions}

In the proposed platform, the Josephson junctions are formed in a carbon nanotube with a non-negligible length with respect to the induced superconducting coherence length in the nanotube, and can therefore not be considered to be in the short junction regime. Moreover, Josephson junctions based on semiconductors routinely achieve transparencies exceeding $\tau>0.9$ \cite{kjaergaard2017transparent, huang2023observation, lee2015ultimately, wu2025ubiquitous}. As shown in Ref. \cite{fatemi2025nonlinearity}, these two features lead to a strong reduction of the nonlinearity of the Josephson junction. Such a suppression has recently been observed experimentally in a carbon-nanotube gatemon \cite{riechert2025carbon}. The resulting self-Kerr nonlinearity of the transmission line resonator reads:
\begin{equation}
K_{11} = \frac{ \lambda\eta_lE_C'}{\hbar},
\end{equation}
where $\lambda$ is the reduction factor previously discussed, $\eta_l$ is the SQUID inductive participation ratio associated with the finite inductance of the transmission line, and $E_C'=e^2/(2C')$, with $C'=C_\Sigma/\Delta u_0^2$ and $C_\Sigma$ the total capacitance to ground of the resonator (see Table.\ref{table1}). For the parameters considered in this work (see Table.\ref{table1}), the reduction factor is $\lambda \simeq 0.1$ (details in Supplementary Note 2.3).

This reduction of $K_{11}$ enhances the dynamical range of the transmission line resonator. As we show below, this feature can be exploited for the generation of mechanical Schrödinger cat states.

\subsection*{Schrödinger mechanical cat-states generation}
\label{sec.3}

\begin{table*}[htbp]
\centering
\begin{tabular}{llll}
\toprule
 & Parameter & Value \\
\midrule
Working-point & Left junction critical current &  $I_\mathrm{c,L} = 2\,\mathrm{nA}$ \\
              & SQUID flux & $\Phi / \Phi_0 = 0$ \\
              & In-plane magnetic field & $B_\parallel = 0 \, \mathrm{T} $ \\
              & SQUID position (from center) & $ 2 x_\mathrm{sq}/l_\mathrm{r} = 0.015 $ \\
              & Single photon electromechanical coupling & $g_0/ 2 \pi = 741\, \mathrm{kHz}$ \\
              & Self-Kerr nonlinearity & $K_{11}/ 2 \pi = 51\, \mathrm{kHz}$ \\
              & Critical photon number & $n_\mathrm{crit} = 298 $ \\
              & Inductive participation ratio & $\eta_\mathrm{l} = 2.6\, \%$ \\
              & Mode-shape discontinuity & $|\Delta u| = 0.25$ \\
              & Effective charging energy & $E_c'/h = (e \Delta u)^2/(2 C_\Sigma h) = 18 \, \mathrm{MHz}$ \\
Cat-state protocol & Resonator drive amplitude  & $\epsilon_\mathrm{d} /2 \pi = 126.3 \, \mathrm{kHz} $ \\
                   & Pump amplitude &  $\epsilon_\mathrm{p} /2 \pi = 62.6 \, \mathrm{MHz}$ \\
                   & Two-phonon electromechanical cooling rate &  $\Gamma_2 = \frac{4g_0^4|\alpha|^2}{\omega_m^2\kappa} = 2 \pi \times 7.88 \, \mathrm{kHz}$ \\
                   & One-phonon electromechanical cooling rate &  $\Gamma_1 = \frac{g_0^2|\alpha|^2 \kappa}{\omega_m^2} = 2 \pi \times 36 \, \mathrm{Hz}$ \\
                   & Thermal decoherence rate &  $\Gamma_\mathrm{th} = (1+ n_\mathrm{th,m}) \gamma_\mathrm{m} = 2 \pi \times 109 \, \mathrm{Hz}$ \\
                   & Phonon thermal population &  $n_\mathrm{th,m} = 5.4 $ \\
                   & Photon thermal population &  $n_\mathrm{th,c} = 0 $ \\
\bottomrule
\end{tabular}
\caption{Parameters of the Schrödinger cat-state generation protocol.}
\label{table2}
\end{table*}

\begin{figure}[!ht]
\includegraphics[width=0.48\textwidth]{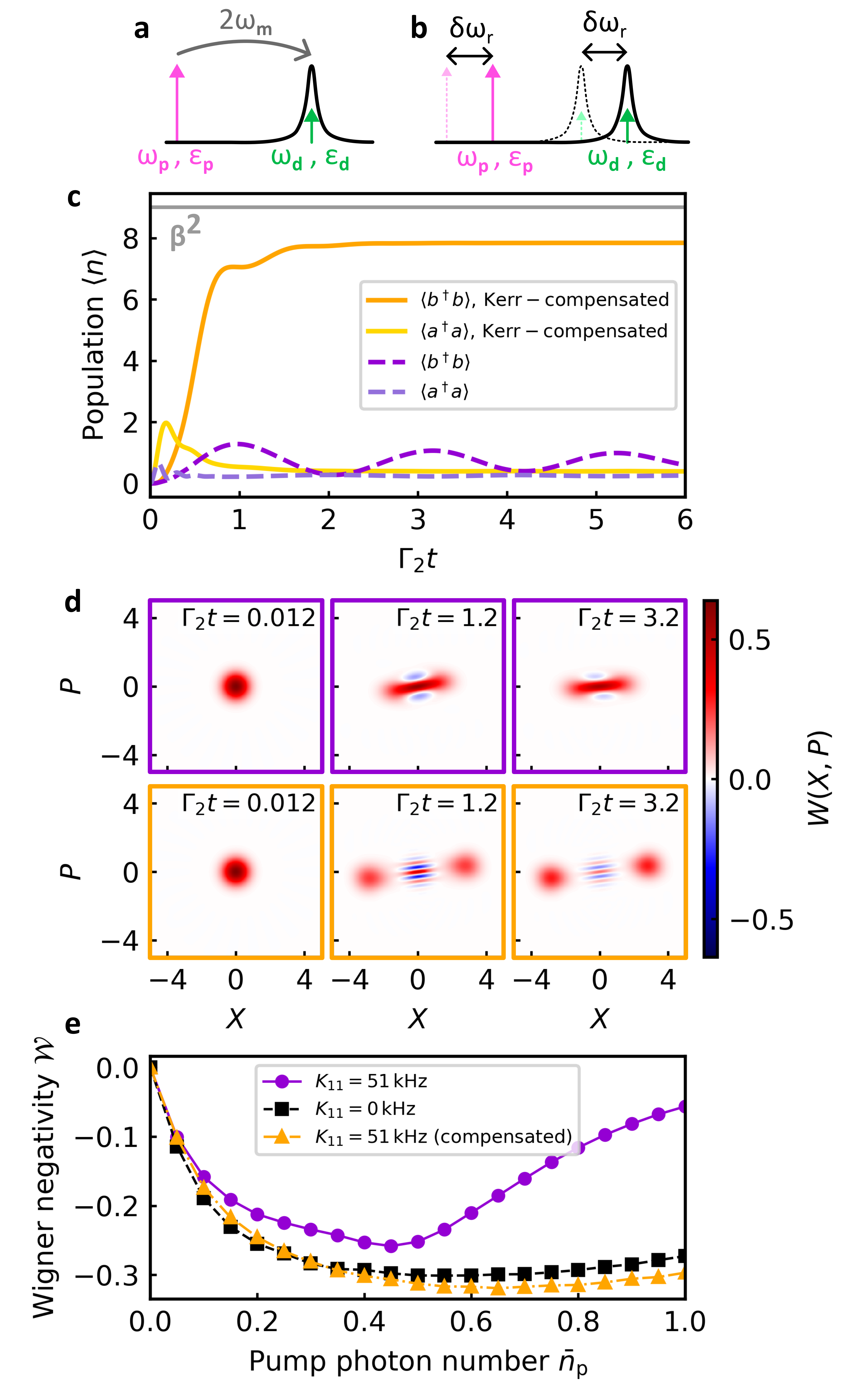}
\caption{\textbf{Mechanical Schrödinger cat state generation.}
\textbf{a.} Schematic in frequency space of the Schrödinger cat state generation protocol as proposed in Ref.\cite{hauer2023nonlinear}. The combination of a pump tone at frequency $\omega_\mathrm{p}/2\pi$ and amplitude $\epsilon_\mathrm{p}$ and a resonator drive tone at $\omega_\mathrm{d}/2\pi$ and amplitude stabilize the mechanical resonator into the subspace of even phonon number.
\textbf{b.} Schematic in frequency space of the adapted protocol with the Kerr compensation. The pump and the drive tones are both shifted by $\delta \omega_\mathrm{r}$.
\textbf{c.}Time evolution of the photon ($\langle \hat{a}^\dagger \hat{a}\rangle$) and phonon ($\langle \hat{b}^\dagger \hat{b}\rangle$) populations, with and without the Kerr compensation. The pump photon number is set to $\bar{n}_\mathrm{p} = 0.8$.
\textbf{d.} Wigner distribution of the mechanical mode at different times of the protocol, without (top row) and with (bottom row) Kerr compensation. The used parameters are summarize in Table.\ref{table2}.
\textbf{e.} Maximum reached Wigner negativity over time as a function of the pump photon number, $\bar{n}_\mathrm{p}$.
}
\label{fig:5}
\end{figure}

\begin{figure}[!ht]
\includegraphics[width=0.42\textwidth]{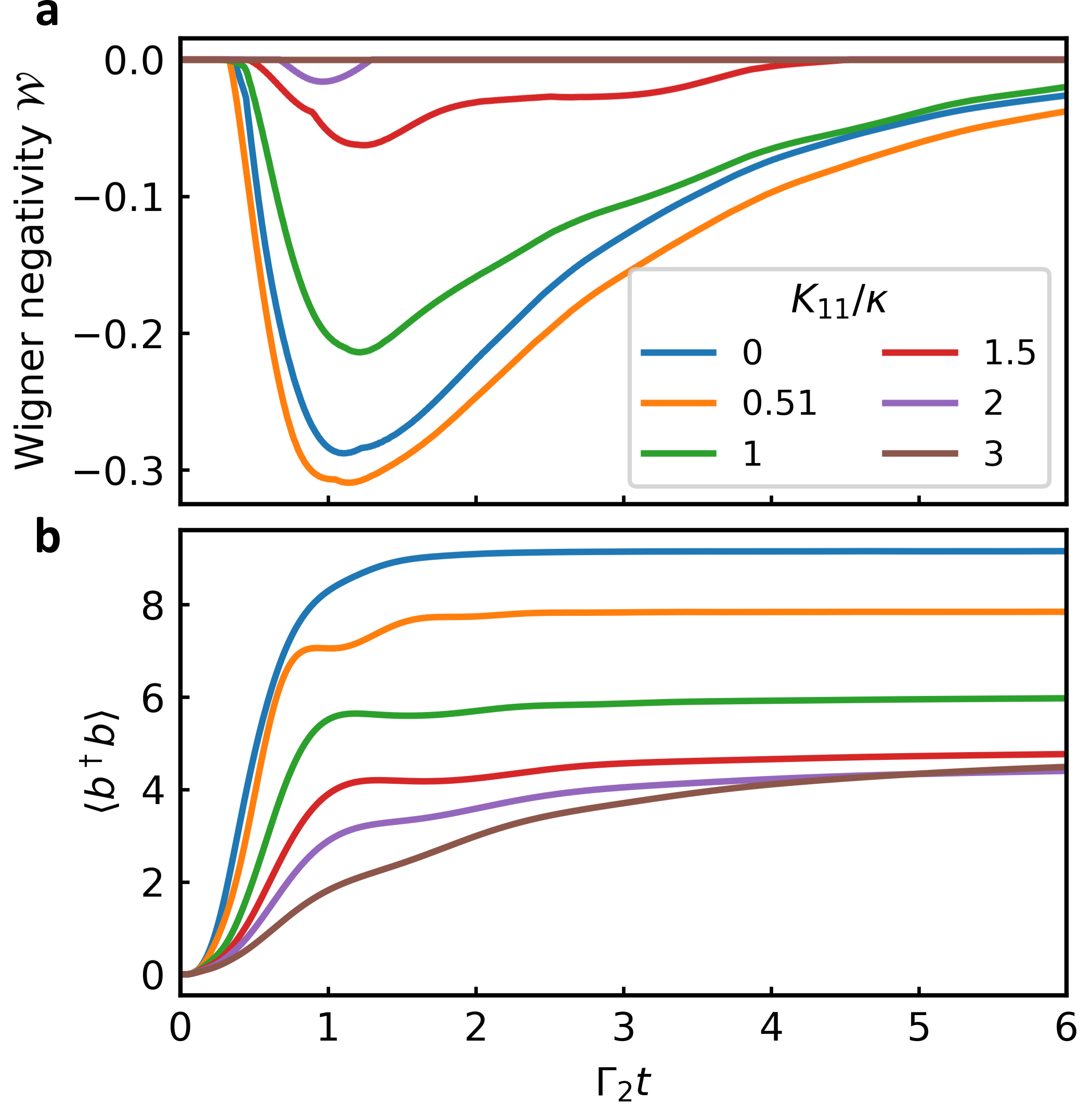}
\caption{\textbf{Mechanical Schrödinger cat state generation with Kerr compensation ($\bar{n}_\mathrm{p} = 0.8$).}
\textbf{a.} Time evolution of the Wigner negativity for different self-Kerr nonlinearity $K_{11}$.
\textbf{b.}. Time evolution of the phonon population for different self-Kerr nonlinearity $K_{11}$.
}
\label{fig:6}
\end{figure}

% The characteristic time scale is $\Gamma_2^{-1} = \kappa \omega_\mathrm{m} / 4 g_0^4 \alpha^2$.

%include in this last section:
% - working parameter space (ie: fig 4)
% - table of parameters of the chosen working point (+link to SI where we justify these parameters)
% - Schrödinger cat state generation (modify due to K11 + drive are shifted ??)
% - reduced K11 inflence on the Wigner negativity

We now show that the proposed platform can implement a reservoir engineering protocol for the generation of mechanical Schrödinger cat states \cite{leghtas2015confining, lescanne2020exponential, hauer2023nonlinear}. The central idea is to engineer both two-phonon driving and two-phonon dissipation processes. Since these processes conserve phonon-number parity, the mechanical resonator remains confined to either the even- or odd-parity manifold of the Fock-state basis, depending on its initial state. Under the combined action of these coherent and dissipative two-phonon processes, the resonator is deterministically driven toward an even or odd mechanical Schrödinger cat state depending on its intial state \cite{tan2013generation, leghtas2015confining}. 

A key requirement for realizing such two-phonon processes is a source of nonlinearity. As proposed in Ref.\cite{hauer2023nonlinear}, this nonlinearity can be provided by the radiation-pressure interaction itself, provided that the single-photon coupling strength exceeds the cavity linewidth, $g_0 > \kappa$.  It should be noted that this condition is considerably easier to meet than the photon-blockade criterion ($g_0^2 / \omega_\mathrm{m} > \kappa $) which ensures that the mechanically induced Kerr-shift of the photon's frequency is spectrally resolvable \cite{rabl2011photon}. 

Fig.\ref{fig:4} shows \(g_0\), \(n_\mathrm{crit}\), and \(K_{11}\) as functions of the SQUID position \(x_\mathrm{sq}/l_\mathrm{r}\), the single-junction critical current \(I_c\), and the normalized magnetic flux \(\Phi/\Phi_0\). We focus on SQUID positions within $\pm 10\,\%$ of the resonator length about its center. In this range, \(K_{11}\) remains small, which, as shown below, is crucial for implementing the Schrödinger cat-state generation protocol.

We consider a resonator relaxation rate of \(\kappa/2\pi \sim 100\,\mathrm{kHz}\). Such rates are routinely achieved in transmission-line resonators \cite{wang2009improving,ungerer2023performance,biznarova2024intermodulation,li2025fast,roy2026magnetic}, including those made from high-kinetic-inductance superconductors and operated in high magnetic fields \cite{roy2026magnetic}. In Supplementary Note~3.4, we discuss how leakage through the double LC filters and charge noise affect the resonator linewidth.

Panels (a) and (d) of Fig.~\ref{fig:4} show that the single-photon strong-coupling regime (\(g_0 > \kappa\)) is reached over a broad region of parameter space. At \(x_\mathrm{sq}/L = 0\), the SQUID lies at a current node, so its inductive participation ratio vanishes (\(\eta_\mathrm{l}=0\)), giving \(g_0=K_{11}=0\). Moving the SQUID away from the node increases both \(g_0\) and \(K_{11}\).

In addition to the two criteria discussed above, \(n_\mathrm{crit} > 0\) and \(g_0 > \kappa\), the protocol requires a sufficiently strong resonator drive. Because the self-Kerr nonlinearity limits the dynamic range of the resonator, we seek a working point with a small \(K_{11}\). As shown below, \(K_{11} < \kappa\) is sufficient under these conditions to generate a mechanical Schrödinger cat state with significant Wigner negativity.

We choose a working point at \(x_\mathrm{sq}/L = 0.7\,\%\), \(I_c = 2\,\mathrm{nA}\), and \(\Phi = 0\), for which \(g_0/2\pi = 741\,\mathrm{kHz}\), \(n_\mathrm{crit} = 298\), and \(K_{11}/\kappa = 0.51\). At zero flux, the electromechanical coupling is entirely charge mediated. For the chosen SQUID position and critical current, the charge-mediated contribution remains dominant as the flux increases. Increasing the flux would therefore mainly increase \(K_{11}\), with only a small gain in \(g_0\).

In contrast to other platforms based on flux-mediated coupling \cite{zoepfl2023kerr,dhiman2026self}, our platform can reach the energy hierarchy \(g_0 > \kappa > K_{11}\) required to implement the Schrödinger cat-state generation protocol \cite{hauer2023nonlinear}. Two features make this hierarchy possible: the use of charge-mediated coupling and the reduction in the self-Kerr nonlinearity \(K_{11}\) due to the nonsinusoidal current–phase relation of the carbon nanotube junctions.

%To demonstrate the generation of the mechanical Schrödinger cat state, we investigate the evolution of the mechanical resonator's Wigner function. To this end, we numerically solve the Lindblad master equation for the complete electromechanical system under two-phonon driving conditions (details in Supplementary section 5.2). 

To demonstrate the generation of the mechanical Schrödinger cat state, we numerically solve the Lindblad master equation for the complete electromechanical system under two-phonon driving conditions (details in Supplementary section 5.2). This includes a pump tone at frequency $\omega_\mathrm{p} = \omega_\mathrm{d} - 2 \omega_\mathrm{m}$ and amplitude $\epsilon_\mathrm{p}$, as well as a drive tone in resonance with the transmission-line resonator ($\omega_\mathrm{d} = \omega_\mathrm{r}$) with amplitude $\epsilon_\mathrm{d}$  as depicted in Fig.\ref{fig:5}.a \cite{hauer2023nonlinear}. 

One effect of the self-Kerr nonlinearity $K_{11}$ is to shift in frequency the transition 0 to 1 photon in the transmission-line resonator by an amount: $\delta \omega_\mathrm{r, 0\rightarrow1} = K_{11} (1 + 4 \bar{n}_\mathrm{p})$. Here, we compensate for this effect and consider an adapted protocol where the pump and the drive tones are both shifted by $\delta \omega_\mathrm{r}$ (see Fig.\ref{fig:5}.b).

Fig.\ref{fig:5}.c shows representative time traces of the photon and phonon populations for both protocols. Table~\ref{table2} summarizes the key protocol parameters. We choose the drive amplitude \(\epsilon_\mathrm{d}\) to give a target cat-state size of \(\beta = \sqrt{|\epsilon_\mathrm{d}|\omega_\mathrm{m}/(\alpha g_0^2)} = 3\) for \(K_{11}=0\). The mean pump photon number is \(\bar{n}_\mathrm{p} = |\alpha|^2 = 0.8\), where \(\alpha = \epsilon_\mathrm{p}/(\omega_\mathrm{p}-\omega_\mathrm{r}+i\kappa/2)\) is the steady-state amplitude induced by the pump tone in the transmission-line resonator. We assume that both resonators are initially in their ground states.

At \(10\,\mathrm{mK}\), the thermal populations of the transmission-line resonator and the mechanical resonator are \(n_\mathrm{c,th} = 10^{-5}\) and \(n_\mathrm{m,th} = 5.4\), respectively. We therefore assume that the mechanical resonator is cooled to its ground state before the cat-state generation protocol begins. This could be achieved using sideband cooling \cite{teufel2011sideband} (see Supplementary Note 5.1 for details). The mechanical Schrödinger cat state forms on a timescale set by \(1/\Gamma_2\), where \(\Gamma_2 = 4g_0^4\alpha^2/(\kappa\omega_\mathrm{m}^2)\) is the two-phonon cooling rate \cite{hauer2023nonlinear}. The applied tones also induce single-phonon loss at a rate \(\Gamma_1 = g_0^2\alpha^2\kappa/\omega_\mathrm{m}^2\). Generating a mechanical cat state requires \(\Gamma_2 > \Gamma_1 + \Gamma_\mathrm{th}\), where \(\Gamma_\mathrm{th} = (1+n_\mathrm{m,th})\gamma_\mathrm{m}\) is the thermal phonon-loss rate. At the chosen working point, we have \(\Gamma_2 / (\Gamma_1 + \Gamma_\mathrm{th}) = 54.4\).

With Kerr compensation, the mean phonon population approaches \(\beta^2\), the value expected for the target cat state in the absence of self-Kerr nonlinearity. Without compensation, the drive tone is detuned from the Kerr-shifted resonance of the transmission-line resonator. During the transient response, the field in the resonator accumulates a phase relative to the drive, giving rise to oscillations in the photon population. Through the electromechanical coupling, these oscillations also appear in the phonon population.

Fig.\ref{fig:5}.d shows three snapshots of the mechanical Wigner function for each protocol. With Kerr compensation, the interference fringes are more pronounced and the Wigner negativity is larger. Fig.\ref{fig:5}.e shows the maximum Wigner negativity reached during the simulated time evolution as a function of the mean pump photon number \(\bar{n}_\mathrm{p}\). At low pump photon numbers, the Kerr-induced frequency shift \(\delta\omega_\mathrm{r}\) is smaller than the resonator linewidth \(\kappa\), and significant Wigner negativity is reached even without compensation. For \(\bar{n}_\mathrm{p} > 0.5\), the shift exceeds \(\kappa\), and the maximum Wigner negativity approaches zero for the uncompensated protocol.

One can notice that for the shifted protocol, the Wigner negativity reached values even lower than in absence of the self-Kerr nonlinearity. This can be explained by the fact that for $K_{11} /\kappa = 0.51$ the cat-state size is lower than when $K_{11} = 0$ (see Fig.\ref{fig:5}.c), and that the decoherence time of the cat state is proportional to $|\beta|^2$ (\cite{hauer2023nonlinear}.

With Kerr compensation, the Wigner function can reach a more negative minimum than in the absence of self-Kerr nonlinearity. This may be partly explained by the smaller cat-state size at \(K_{11}/\kappa = 0.51\) compared with \(K_{11}=0\) ( see Fig.\ref{fig:5}.c). The cat-state decoherence rate scales as \(|\beta|^2\) \cite{hauer2023nonlinear}, so a smaller cat state retains its coherence for longer.

%One can see that the intracavity photon number remains well below $10$, demonstrating that the constraint $n < 10$ does not limit the performance of the protocol. 

We now examine how the self-Kerr nonlinearity \(K_{11}\) affects the generation of mechanical Schrödinger cat states. Fig.\ref{fig:6} shows the time evolution of the Wigner negativity and the phonon population for several values of \(K_{11}\). For \(K_{11}/\kappa > 1\), both the Wigner negativity and the cat-state size are strongly reduced. This is due to the fact that the frequency of the transition m to m+1 photons is shifted by $ \delta \omega_\mathrm{r, m\rightarrow m+1} =  K_{11}(m+1+4\bar{n}_\mathrm{p})$. Therefore, as soon as $ \delta \omega_\mathrm{r, 1\rightarrow 2} -  \delta \omega_\mathrm{r, 0\rightarrow 1} > \kappa$, the efficiency of the protocol is strongly reduced, even with the Kerr-compensation shift. The reduction of \(K_{11}\) due to the nonsinusoidal current-phase relation of the carbon nanotube junctions therefore favors the generation of mechanical cat states with high Wigner negativity.

%another possibility not explored in th present work, would be to pulse
%- this is where we could pulse the coupling, and turn off the coupling and let the Schrödinger cat state evolve in the linear mechanical resonator. 

% - These two processes rely on 3-wave mixing
% - the two-phonon processes have to dominate over the single-phonon counterpart
% - to produce significant negativity of the Wigner function.

\subsection*{Conclusion}

We have presented an electromechanical platform based on an inductive coupling scheme, in which a carbon nanotube SQUID is embedded in a transmission line resonator. Two types of electromechanical coupling were discussed: the conventional flux-mediated coupling and the less commonly studied charge-mediated coupling. A key feature of the proposed platform is the ability to change the location of the SQUID within the electromagnetic mode of the resonator, providing an additional tuning knob.  Furthermore, the use of Josephson junctions with non-sinusoidal current phase relation results in a strong reduction of the self-Kerr nonlinearity. This allows the proposed platform to reach the energy hierarchy $ g_0 > \kappa > K_{11}$. Finally, we demonstrate that in this regime, this platform can implement a Schrödinger cat state generation protocol \cite{hauer2023nonlinear} including a partial compensation of the Kerr-shift. 

%We show that this system can reach the strong-coupling regime using parameters already accessible in current experiments.
%Such mechanical Schrödinger cat states constitute examples of massive quantum superpositions that could be used to test decoherence mechanisms induced by general relativity \cite{gely2021superconducting}.

%\begin{acknowledgments}
% Put your acknowledgments here.
%\end{acknowledgments}
\bibliographystyle{unsrt}
\bibliography{biblio}

@article{rodrigues2019coupling,
  title={Coupling microwave photons to a mechanical resonator using quantum interference},
  author={Rodrigues, IC and Bothner, D and Steele, GA},
  journal={Nature communications},
  volume={10},
  number={1},
  pages={5359},
  year={2019},
  publisher={Nature Publishing Group UK London}
}

@article{schmidt2020sideband,
  title={Sideband-resolved resonator electromechanics based on a nonlinear Josephson inductance probed on the single-photon level},
  author={Schmidt, Philip and T. Amawi, Mohammad and Pogorzalek, Stefan and Deppe, Frank and Marx, Achim and Gross, Rudolf and Huebl, Hans},
  journal={Communications Physics},
  volume={3},
  number={1},
  pages={233},
  year={2020},
  publisher={Nature Publishing Group UK London}
}

@article{bera2021large,
  title={Large flux-mediated coupling in hybrid electromechanical system with a transmon qubit},
  author={Bera, Tanmoy and Majumder, Sourav and Sahu, Sudhir Kumar and Singh, Vibhor},
  journal={Communications Physics},
  volume={4},
  number={1},
  pages={12},
  year={2021},
  publisher={Nature Publishing Group UK London}
}

@article{zoepfl2020single,
  title={Single-photon cooling in microwave magnetomechanics},
  author={Zoepfl, D and Juan, ML and Schneider, CMF and Kirchmair, G},
  journal={Physical Review Letters},
  volume={125},
  number={2},
  pages={023601},
  year={2020},
  publisher={APS}
}

@article{khosla2018displacemon,
  title={Displacemon electromechanics: how to detect quantum interference in a nanomechanical resonator},
  author={Khosla, Kiran E and Vanner, Michael R and Ares, Natalia and Laird, Edward Alexander},
  journal={Physical Review X},
  volume={8},
  number={2},
  pages={021052},
  year={2018},
  publisher={APS}
}

@article{bourassa2012josephson,
  title={Josephson-junction-embedded transmission-line resonators: From Kerr medium to in-line transmon},
  author={Bourassa, J and Beaudoin, F and Gambetta, Jay M and Blais, A},
  journal={Physical Review A},
  volume={86},
  number={1},
  pages={013814},
  year={2012},
  publisher={APS}
}

@article{hauer2023nonlinear,
  title={Nonlinear Sideband Cooling to a Cat State of Motion},
  author={Hauer, BD and Combes, Joshua and Teufel, JD},
  journal={Physical Review Letters},
  volume={130},
  number={21},
  pages={213604},
  year={2023},
  publisher={APS}
}

@article{moser2014nanotube,
  title={Nanotube mechanical resonators with quality factors of up to 5 million},
  author={Moser, Joel and Eichler, Alexander and G{\"u}ttinger, Johannes and Dykman, Mark I and Bachtold, Adrian},
  journal={Nature nanotechnology},
  volume={9},
  number={12},
  pages={1007--1011},
  year={2014},
  publisher={Nature Publishing Group UK London}
}

@article{aspelmeyer2014cavity,
  title={Cavity optomechanics},
  author={Aspelmeyer, Markus and Kippenberg, Tobias J and Marquardt, Florian},
  journal={Reviews of Modern Physics},
  volume={86},
  number={4},
  pages={1391},
  year={2014},
  publisher={APS}
}

@article{vijay2009invited,
  title={Invited review article: The Josephson bifurcation amplifier},
  author={Vijay, R and Devoret, MH and Siddiqi, I},
  journal={Review of Scientific Instruments},
  volume={80},
  number={11},
  year={2009},
  publisher={AIP Publishing}
}

@article{nigg2012black,
  title={Black-box superconducting circuit quantization},
  author={Nigg, Simon E and Paik, Hanhee and Vlastakis, Brian and Kirchmair, Gerhard and Shankar, Shyam and Frunzio, Luigi and Devoret, MH and Schoelkopf, RJ and Girvin, SM},
  journal={Physical review letters},
  volume={108},
  number={24},
  pages={240502},
  year={2012},
  publisher={APS}
}

@article{leib2012networks,
  title={Networks of nonlinear superconducting transmission line resonators},
  author={Leib, Martin and Deppe, Frank and Marx, Achim and Gross, Rudolf and Hartmann, Michael J},
  journal={New Journal of Physics},
  volume={14},
  number={7},
  pages={075024},
  year={2012},
  publisher={IOP Publishing}
}

@article{tancredi2013bifurcation,
  title={Bifurcation, mode coupling and noise in a nonlinear multimode superconducting microwave resonator},
  author={Tancredi, G and Ithier, G and Meeson, PJ},
  journal={Applied Physics Letters},
  volume={103},
  number={6},
  year={2013},
  publisher={AIP Publishing}
}

@article{yamamoto2008flux,
  title={Flux-driven Josephson parametric amplifier},
  author={Yamamoto, Tsuyoshi and Inomata, K and Watanabe, M and Matsuba, K and Miyazaki, T and Oliver, William D and Nakamura, Yasunobu and Tsai, JS},
  journal={Applied Physics Letters},
  volume={93},
  number={4},
  year={2008},
  publisher={AIP Publishing}
}

@article{aumentado2020superconducting,
  title={Superconducting parametric amplifiers: The state of the art in Josephson parametric amplifiers},
  author={Aumentado, Jose},
  journal={IEEE Microwave magazine},
  volume={21},
  number={8},
  pages={45--59},
  year={2020},
  publisher={IEEE}
}

@article{padurariu2012effect,
  title={Effect of mechanical resonance on Josephson dynamics},
  author={Padurariu, C and Keijzers, CJH and Nazarov, Yu V},
  journal={Physical Review B},
  volume={86},
  number={15},
  pages={155448},
  year={2012},
  publisher={APS}
}

@article{schneider2012coupling,
  title={Coupling carbon nanotube mechanics to a superconducting circuit},
  author={Schneider, BH and Etaki, S and Van Der Zant, HSJ and Steele, GA},
  journal={Scientific reports},
  volume={2},
  number={1},
  pages={599},
  year={2012},
  publisher={Nature Publishing Group UK London}
}

@article{kaikkonen2020suspended,
  title={Suspended superconducting weak links from aerosol-synthesized single-walled carbon nanotubes},
  author={Kaikkonen, Jukka-Pekka and Sebastian, Abhilash Thanniyil and Laiho, Patrik and Wei, Nan and Will, Marco and Liao, Yongping and Kauppinen, Esko I and Hakonen, Pertti J},
  journal={Nano Research},
  volume={13},
  pages={3433--3438},
  year={2020},
  publisher={Springer}
}

@article{shevchuk2017strong,
  title={Strong and tunable couplings in flux-mediated optomechanics},
  author={Shevchuk, Olga and Steele, Gary A and Blanter, Ya M},
  journal={Physical Review B},
  volume={96},
  number={1},
  pages={014508},
  year={2017},
  publisher={APS}
}

@article{samanta2023nonlinear,
  title={Nonlinear nanomechanical resonators approaching the quantum ground state},
  author={Samanta, C and De Bonis, SL and M{\o}ller, CB and Tormo-Queralt, R and Yang, W and Urgell, C and Stamenic, B and Thibeault, B and Jin, Y and Czaplewski, DA and others},
  journal={Nature Physics},
  volume={19},
  number={9},
  pages={1340--1344},
  year={2023},
  publisher={Nature Publishing Group UK London}
}

@article{fatemi2025nonlinearity,
  title={Nonlinearity of transparent SNS weak links decreases sharply with length},
  author={Fatemi, Valla and Kurilovich, Pavel and Akhmerov, Anton R and Van Heck, Bernard},
  journal={SciPost Physics},
  volume={18},
  number={3},
  pages={091},
  year={2025}
}

@article{leghtas2015confining,
  title={Confining the state of light to a quantum manifold by engineered two-photon loss},
  author={Leghtas, Zaki and Touzard, Steven and Pop, Ioan M and Kou, Angela and Vlastakis, Brian and Petrenko, Andrei and Sliwa, Katrina M and Narla, Anirudh and Shankar, Shyam and Hatridge, Michael J and others},
  journal={Science},
  volume={347},
  number={6224},
  pages={853--857},
  year={2015},
  publisher={American Association for the Advancement of Science}
}

@article{lescanne2020exponential,
  title={Exponential suppression of bit-flips in a qubit encoded in an oscillator},
  author={Lescanne, Rapha{\"e}l and Villiers, Marius and Peronnin, Th{\'e}au and Sarlette, Alain and Delbecq, Matthieu and Huard, Benjamin and Kontos, Takis and Mirrahimi, Mazyar and Leghtas, Zaki},
  journal={Nature Physics},
  volume={16},
  number={5},
  pages={509--513},
  year={2020},
  publisher={Nature Publishing Group UK London}
}

@inproceedings{beenakker1992resonant,
  title={Resonant Josephson current through a quantum dot},
  author={Beenakker, CWJ and Van Houten, H},
  booktitle={Single-Electron Tunneling and Mesoscopic Devices: Proceedings of the 4th International Conference SQUID’91 (Sessions on SET and Mesoscopic Devices), Berlin, Fed. Rep. of Germany, June 18--21, 1991},
  pages={175--179},
  year={1992},
  organization={Springer}
}

@article{teufel2011sideband,
  title={Sideband cooling of micromechanical motion to the quantum ground state},
  author={Teufel, John D and Donner, Tobias and Li, Dale and Harlow, Jennifer W and Allman, MS and Cicak, Katarina and Sirois, Adam J and Whittaker, Jed D and Lehnert, Konrad W and Simmonds, Raymond W},
  journal={Nature},
  volume={475},
  number={7356},
  pages={359--363},
  year={2011},
  publisher={Nature Publishing Group UK London}
}

@article{chan2011laser,
  title={Laser cooling of a nanomechanical oscillator into its quantum ground state},
  author={Chan, Jasper and Alegre, TP Mayer and Safavi-Naeini, Amir H and Hill, Jeff T and Krause, Alex and Gr{\"o}blacher, Simon and Aspelmeyer, Markus and Painter, Oskar},
  journal={Nature},
  volume={478},
  number={7367},
  pages={89--92},
  year={2011},
  publisher={Nature Publishing Group UK London}
}

@article{kotler2021direct,
  title={Direct observation of deterministic macroscopic entanglement},
  author={Kotler, Shlomi and Peterson, Gabriel A and Shojaee, Ezad and Lecocq, Florent and Cicak, Katarina and Kwiatkowski, Alex and Geller, Shawn and Glancy, Scott and Knill, Emanuel and Simmonds, Raymond W and others},
  journal={Science},
  volume={372},
  number={6542},
  pages={622--625},
  year={2021},
  publisher={American Association for the Advancement of Science}
}

@article{ockeloen2018stabilized,
  title={Stabilized entanglement of massive mechanical oscillators},
  author={Ockeloen-Korppi, CF and Damsk{\"a}gg, E and Pirkkalainen, J-M and Asjad, M and Clerk, AA and Massel, F and Woolley, MJ and Sillanp{\"a}{\"a}, MA},
  journal={Nature},
  volume={556},
  number={7702},
  pages={478--482},
  year={2018},
  publisher={Nature Publishing Group UK London}
}

@article{sletten2019resolving,
  title={Resolving phonon Fock states in a multimode cavity with a double-slit qubit},
  author={Sletten, Lucas R and Moores, Bradley A and Viennot, Jeremie J and Lehnert, Konrad W},
  journal={Physical Review X},
  volume={9},
  number={2},
  pages={021056},
  year={2019},
  publisher={APS}
}

@article{yang2024mechanical,
  title={A mechanical qubit},
  author={Yang, Yu and Kladari{\'c}, Igor and Drimmer, Maxwell and von L{\"u}pke, Uwe and Lenterman, Daan and Bus, Joost and Marti, Stefano and Fadel, Matteo and Chu, Yiwen},
  journal={Science},
  volume={386},
  number={6723},
  pages={783--788},
  year={2024},
  publisher={American Association for the Advancement of Science}
}

@article{wollman2015quantum,
  title={Quantum squeezing of motion in a mechanical resonator},
  author={Wollman, Emma Edwina and Lei, CU and Weinstein, AJ and Suh, J and Kronwald, A and Marquardt, F and Clerk, Aashish A and Schwab, KC},
  journal={Science},
  volume={349},
  number={6251},
  pages={952--955},
  year={2015},
  publisher={American Association for the Advancement of Science}
}

@article{o2010quantum,
  title={Quantum ground state and single-phonon control of a mechanical resonator},
  author={O’Connell, Aaron D and Hofheinz, Max and Ansmann, Markus and Bialczak, Radoslaw C and Lenander, Mike and Lucero, Erik and Neeley, Matthew and Sank, Daniel and Wang, H and Weides, Martin and others},
  journal={Nature},
  volume={464},
  number={7289},
  pages={697--703},
  year={2010},
  publisher={Nature Publishing Group UK London}
}

@article{chu2018creation,
  title={Creation and control of multi-phonon Fock states in a bulk acoustic-wave resonator},
  author={Chu, Yiwen and Kharel, Prashanta and Yoon, Taekwan and Frunzio, Luigi and Rakich, Peter T and Schoelkopf, Robert J},
  journal={Nature},
  volume={563},
  number={7733},
  pages={666--670},
  year={2018},
  publisher={Nature Publishing Group UK London}
}

@article{hofheinz2008generation,
  title={Generation of Fock states in a superconducting quantum circuit},
  author={Hofheinz, Max and Weig, EM and Ansmann, M and Bialczak, Radoslaw C and Lucero, Erik and Neeley, M and O’connell, AD and Wang, H and Martinis, John M and Cleland, AN},
  journal={Nature},
  volume={454},
  number={7202},
  pages={310--314},
  year={2008},
  publisher={Nature Publishing Group UK London}
}

@article{hofheinz2009synthesizing,
  title={Synthesizing arbitrary quantum states in a superconducting resonator},
  author={Hofheinz, Max and Wang, H and Ansmann, Markus and Bialczak, Radoslaw C and Lucero, Erik and Neeley, Matthew and O'connell, AD and Sank, Daniel and Wenner, J and Martinis, John M and others},
  journal={Nature},
  volume={459},
  number={7246},
  pages={546--549},
  year={2009},
  publisher={Nature Publishing Group UK London}
}

@article{bild2023schrodinger,
  title={Schr{\"o}dinger cat states of a 16-microgram mechanical oscillator},
  author={Bild, Marius and Fadel, Matteo and Yang, Yu and Von L{\"u}pke, Uwe and Martin, Phillip and Bruno, Alessandro and Chu, Yiwen},
  journal={Science},
  volume={380},
  number={6642},
  pages={274--278},
  year={2023},
  publisher={American Association for the Advancement of Science}
}

@article{wollack2022quantum,
  title={Quantum state preparation and tomography of entangled mechanical resonators},
  author={Wollack, E Alex and Cleland, Agnetta Y and Gruenke, Rachel G and Wang, Zhaoyou and Arrangoiz-Arriola, Patricio and Safavi-Naeini, Amir H},
  journal={Nature},
  volume={604},
  number={7906},
  pages={463--467},
  year={2022},
  publisher={Nature Publishing Group UK London}
}

@article{viennot2018phonon,
  title={Phonon-number-sensitive electromechanics},
  author={Viennot, Jeremie J and Ma, Xizheng and Lehnert, Konrad W},
  journal={Physical review letters},
  volume={121},
  number={18},
  pages={183601},
  year={2018},
  publisher={APS}
}

@article{arrangoiz2019resolving,
  title={Resolving the energy levels of a nanomechanical oscillator},
  author={Arrangoiz-Arriola, Patricio and Wollack, E Alex and Wang, Zhaoyou and Pechal, Marek and Jiang, Wentao and McKenna, Timothy P and Witmer, Jeremy D and Van Laer, Rapha{\"e}l and Safavi-Naeini, Amir H},
  journal={Nature},
  volume={571},
  number={7766},
  pages={537--540},
  year={2019},
  publisher={Nature Publishing Group UK London}
}

@article{lahaye2009nanomechanical,
  title={Nanomechanical measurements of a superconducting qubit},
  author={LaHaye, MD and Suh, J and Echternach, PM and Schwab, Keith C and Roukes, Michael L},
  journal={Nature},
  volume={459},
  number={7249},
  pages={960--964},
  year={2009},
  publisher={Nature Publishing Group UK London}
}

@article{reed2017faithful,
  title={Faithful conversion of propagating quantum information to mechanical motion},
  author={Reed, AP and Mayer, KH and Teufel, JD and Burkhart, LD and Pfaff, W and Reagor, M and Sletten, L and Ma, X and Schoelkopf, RJ and Knill, E and others},
  journal={Nature Physics},
  volume={13},
  number={12},
  pages={1163--1167},
  year={2017},
  publisher={Nature Publishing Group UK London}
}

@article{teufel2011circuit,
  title={Circuit cavity electromechanics in the strong-coupling regime},
  author={Teufel, John D and Li, Dale and Allman, Michael S and Cicak, Katarina and Sirois, AJ and Whittaker, Jed D and Simmonds, RW},
  journal={Nature},
  volume={471},
  number={7337},
  pages={204--208},
  year={2011},
  publisher={Nature Publishing Group UK London}
}

@article{bera2024single,
  title={Single-photon induced instabilities in a cavity electromechanical device},
  author={Bera, Tanmoy and Kandpal, Mridul and Agarwal, Girish S and Singh, Vibhor},
  journal={Nature Communications},
  volume={15},
  number={1},
  pages={7115},
  year={2024},
  publisher={Nature Publishing Group UK London}
}

@article{blencowe2007quantum,
  title={Quantum analysis of a linear dc SQUID mechanical displacement detector},
  author={Blencowe, MP and Buks, E},
  journal={Physical Review B—Condensed Matter and Materials Physics},
  volume={76},
  number={1},
  pages={014511},
  year={2007},
  publisher={APS}
}

@article{buks2007displacement,
  title={Displacement detection with a vibrating rf superconducting interference device: Beating the standard linear limit},
  author={Buks, Eyal and Zaitsev, Stav and Segev, Eran and Abdo, Baleegh and Blencowe, MP},
  journal={Physical Review E—Statistical, Nonlinear, and Soft Matter Physics},
  volume={76},
  number={2},
  pages={026217},
  year={2007},
  publisher={APS}
}

@article{nation2008quantum,
  title={Quantum analysis of a nonlinear microwave cavity-embedded dc SQUID displacement detector},
  author={Nation, PD and Blencowe, MP and Buks, E},
  journal={Physical Review B—Condensed Matter and Materials Physics},
  volume={78},
  number={10},
  pages={104516},
  year={2008},
  publisher={APS}
}

@article{nation2016ultrastrong,
  title={Ultrastrong optomechanics incorporating the dynamical Casimir effect},
  author={Nation, PD and Suh, J and Blencowe, MP},
  journal={Physical Review A},
  volume={93},
  number={2},
  pages={022510},
  year={2016},
  publisher={APS}
}

@article{cleuziou2006carbon,
  title={Carbon nanotube superconducting quantum interference device},
  author={Cleuziou, J-P and Wernsdorfer, Wolfgang and Bouchiat, V and Ondar{\c{c}}uhu, Thierry and Monthioux, Marc},
  journal={Nature nanotechnology},
  volume={1},
  number={1},
  pages={53--59},
  year={2006},
  publisher={Nature Publishing Group}
}

@article{jarillo2006quantum,
  title={Quantum supercurrent transistors in carbon nanotubes},
  author={Jarillo-Herrero, Pablo and Van Dam, Jorden A and Kouwenhoven, Leo P},
  journal={Nature},
  volume={439},
  number={7079},
  pages={953--956},
  year={2006},
  publisher={Nature Publishing Group UK London}
}

@article{vanner2011pulsed,
  title={Pulsed quantum optomechanics},
  author={Vanner, Michael R and Pikovski, Igor and Cole, Garrett D and Kim, Myung Shik and Brukner, {\v{C}} and Hammerer, Klemens and Milburn, Gerard J and Aspelmeyer, Markus},
  journal={Proceedings of the National Academy of Sciences},
  volume={108},
  number={39},
  pages={16182--16187},
  year={2011},
  publisher={National Academy of Sciences}
}

@article{bozkurt2025mechanical,
  title={A mechanical quantum memory for microwave photons},
  author={Bozkurt, Alk{\i}m B and Golami, Omid and Yu, Yue and Tian, Hao and Mirhosseini, Mohammad},
  journal={Nature Physics},
  volume={21},
  number={9},
  pages={1469--1474},
  year={2025},
  publisher={Nature Publishing Group UK London}
}

@article{hann2019hardware,
  title={Hardware-efficient quantum random access memory with hybrid quantum acoustic systems},
  author={Hann, Connor T and Zou, Chang-Ling and Zhang, Yaxing and Chu, Yiwen and Schoelkopf, Robert J and Girvin, Steven M and Jiang, Liang},
  journal={Physical review letters},
  volume={123},
  number={25},
  pages={250501},
  year={2019},
  publisher={APS}
}

@article{pechal2019superconducting,
  title={Superconducting circuit quantum computing with nanomechanical resonators as storage},
  author={Pechal, Marek and Arrangoiz-Arriola, Patricio and Safavi-Naeini, Amir H},
  journal={Quantum Science and Technology},
  volume={4},
  number={1},
  pages={015006},
  year={2019},
  publisher={IOP Publishing}
}

@article{noury2019layering,
  title={Layering transition in superfluid helium adsorbed on a carbon nanotube mechanical resonator},
  author={Noury, Adrien and Vergara-Cruz, Jorge and Morfin, Pascal and Pla{\c{c}}ais, Bernard and Gordillo, Maria C and Boronat, Jordi and Balibar, S{\'e}bastien and Bachtold, Adrian},
  journal={Physical review letters},
  volume={122},
  number={16},
  pages={165301},
  year={2019},
  publisher={APS}
}

@article{wu2010one,
  title={One-step direct transfer of pristine single-walled carbon nanotubes for functional nanoelectronics},
  author={Wu, Chung Chiang and Liu, Chang Hua and Zhong, Zhaohui},
  journal={Nano letters},
  volume={10},
  number={3},
  pages={1032--1036},
  year={2010},
  publisher={ACS Publications}
}

@inproceedings{muoth2012transfer,
  title={Transfer of carbon nanotubes onto microactuators for hysteresis-free transistors at low thermal budget},
  author={Muoth, M and Hierold, C},
  booktitle={2012 IEEE 25th international conference on micro electro mechanical systems (MEMS)},
  pages={1352--1355},
  year={2012},
  organization={IEEE}
}

@article{pei2012valley,
  title={Valley--spin blockade and spin resonance in carbon nanotubes},
  author={Pei, Fei and Laird, Edward A and Steele, Gary A and Kouwenhoven, Leo P},
  journal={Nature nanotechnology},
  volume={7},
  number={10},
  pages={630--634},
  year={2012},
  publisher={Nature Publishing Group UK London}
}

@article{waissman2013realization,
  title={Realization of pristine and locally tunable one-dimensional electron systems in carbon nanotubes},
  author={Waissman, Jonah and Honig, Maayan and Pecker, Sharon and Benyamini, Avishai and Hamo, Assaf and Ilani, Shahal},
  journal={Nature nanotechnology},
  volume={8},
  number={8},
  pages={569--574},
  year={2013},
  publisher={Nature Publishing Group UK London}
}

@article{cubaynes2020nanoassembly,
  title={Nanoassembly technique of carbon nanotubes for hybrid circuit-QED},
  author={Cubaynes, T and Contamin, LC and Dartiailh, MC and Desjardins, MM and Cottet, Audrey and Delbecq, MR and Kontos, T},
  journal={Applied Physics Letters},
  volume={117},
  number={11},
  year={2020},
  publisher={AIP Publishing}
}

@article{althuon2024nano,
  title={Nano-assembled open quantum dot nanotube devices},
  author={Althuon, Tim and Cubaynes, Tino and Auer, Aljoscha and S{\"u}rgers, Christoph and Wernsdorfer, Wolfgang},
  journal={Communications Materials},
  volume={5},
  number={1},
  pages={5},
  year={2024},
  publisher={Nature Publishing Group UK London}
}

@article{samanta2026probing,
  title={Probing tunable Kerr nonlinearity in graphene Josephson junctions},
  author={Samanta, Priyanka and Sarkar, Joydip and Samuel, Ashish Abhraham and Chand, Madhavi and Watanabe, Kenji and Taniguchi, Takashi and Deshmukh, Mandar M},
  journal={arXiv preprint arXiv:2605.20155},
  year={2026}
}

@article{tan2013generation,
  title={Generation of macroscopic quantum superpositions of optomechanical oscillators by dissipation},
  author={Tan, Huatang and Bariani, F and Li, Gaoxiang and Meystre, P},
  journal={Physical Review A—Atomic, Molecular, and Optical Physics},
  volume={88},
  number={2},
  pages={023817},
  year={2013},
  publisher={APS}
}

@article{kjaergaard2017transparent,
  title={Transparent semiconductor-superconductor interface and induced gap in an epitaxial heterostructure Josephson junction},
  author={Kj{\ae}rgaard, Morten and Suominen, Henri Juhani and Nowak, MP and Akhmerov, AR and Shabani, J and Palmstr{\o}m, CJ and Nichele, Fabrizio and Marcus, Charles M},
  journal={Physical Review Applied},
  volume={7},
  number={3},
  pages={034029},
  year={2017},
  publisher={APS}
}

@article{huang2023observation,
  title={Observation of half-integer Shapiro steps in graphene Josephson junctions},
  author={Huang, Zhujun and Elfeky, Bassel Heiba and Taniguchi, Takashi and Watanabe, Kenji and Shabani, Javad and Shahrjerdi, Davood},
  journal={Applied Physics Letters},
  volume={122},
  number={26},
  year={2023},
  publisher={AIP Publishing}
}

@article{lee2015ultimately,
  title={Ultimately short ballistic vertical graphene Josephson junctions},
  author={Lee, Gil-Ho and Kim, Sol and Jhi, Seung-Hoon and Lee, Hu-Jong},
  journal={Nature communications},
  volume={6},
  number={1},
  pages={6181},
  year={2015},
  publisher={Nature Publishing Group UK London}
}

@article{wu2025ubiquitous,
  title={Ubiquitous missing first Shapiro step in Al-InSb nanosheet Josephson junctions},
  author={Wu, Xingjun and Su, Haitian and Zeng, Chuanchang and Wang, Ji-Yin and Yan, Shili and Pan, Dong and Zhao, Jianhua and Zhang, Po and Xu, HQ},
  journal={Physical Review B},
  volume={112},
  number={18},
  pages={184518},
  year={2025},
  publisher={APS}
}

@article{riechert2025carbon,
  title={The carbon nanotube gatemon qubit},
  author={Riechert, Hannes and Annabi, S and Peugeot, A and Duprez, H and Hantute, M and Watanabe, K and Taniguchi, T and Arrighi, E and Griesmar, J and Pillet, J-D and others},
  journal={Nature Communications},
  volume={16},
  number={1},
  pages={7197},
  year={2025},
  publisher={Nature Publishing Group UK London}
}

@article{wang2009improving,
  title={Improving the coherence time of superconducting coplanar resonators},
  author={Wang, H and Hofheinz, M and Wenner, J and Ansmann, M and Bialczak, RC and Lenander, M and Lucero, Erik and Neeley, M and O’Connell, AD and Sank, D and others},
  journal={Applied Physics Letters},
  volume={95},
  number={23},
  year={2009},
  publisher={AIP Publishing}
}

@article{urgell2020cooling,
  title={Cooling and self-oscillation in a nanotube electromechanical resonator},
  author={Urgell, Carlos and Yang, Wei and De Bonis, Sergio Lucio and Samanta, Chandan and Esplandiu, Maria Jos{\'e} and Dong, Quan and Jin, Yong and Bachtold, Adrian},
  journal={Nature Physics},
  volume={16},
  number={1},
  pages={32--37},
  year={2020},
  publisher={Nature Publishing Group UK London}
}

@article{rabl2011photon,
  title={Photon blockade effect in optomechanical systems},
  author={Rabl, Peter},
  journal={Physical review letters},
  volume={107},
  number={6},
  pages={063601},
  year={2011},
  publisher={APS}
}

@article{splitthoff2024gate,
  title={Gate-tunable kinetic inductance parametric amplifier},
  author={Splitthoff, Lukas Johannes and Wesdorp, Jaap Joachim and Pita-Vidal, Marta and Bargerbos, Arno and Liu, Yu and Andersen, Christian Kraglund},
  journal={Physical Review Applied},
  volume={21},
  number={1},
  pages={014052},
  year={2024},
  publisher={APS}
}

@article{steele2009strong,
  title={Strong coupling between single-electron tunneling and nanomechanical motion},
  author={Steele, Gary A and H{\"u}ttel, Andreas K and Witkamp, Benoit and Poot, Menno and Meerwaldt, Harold B and Kouwenhoven, Leo P and van der Zant, Herre SJ},
  journal={Science},
  volume={325},
  number={5944},
  pages={1103--1107},
  year={2009},
  publisher={American Association for the Advancement of Science}
}

@article{huttel2009carbon,
  title={Carbon nanotubes as ultrahigh quality factor mechanical resonators},
  author={Huttel, Andreas K and Steele, Gary A and Witkamp, Benoit and Poot, Menno and Kouwenhoven, Leo P and van der Zant, Herre SJ},
  journal={Nano letters},
  volume={9},
  number={7},
  pages={2547--2552},
  year={2009},
  publisher={ACS Publications}
}

@article{lassagne2009coupling,
  title={Coupling mechanics to charge transport in carbon nanotube mechanical resonators},
  author={Lassagne, Benjamin and Tarakanov, Yury and Kinaret, Jari and Garcia-Sanchez, Daniel and Bachtold, Adrian},
  journal={Science},
  volume={325},
  number={5944},
  pages={1107--1110},
  year={2009},
  publisher={American Association for the Advancement of Science}
}

@article{laird2012high,
  title={A high quality factor carbon nanotube mechanical resonator at 39 GHz},
  author={Laird, Edward A and Pei, Fei and Tang, Wei and Steele, Gary A and Kouwenhoven, Leo P},
  journal={Nano letters},
  volume={12},
  number={1},
  pages={193--197},
  year={2012},
  publisher={ACS Publications}
}

@article{chaste2012nanomechanical,
  title={A nanomechanical mass sensor with yoctogram resolution},
  author={Chaste, Julien and Eichler, A and Moser, J and Ceballos, G and Rurali, R and Bachtold, A},
  journal={Nature nanotechnology},
  volume={7},
  number={5},
  pages={301--304},
  year={2012},
  publisher={Nature Publishing Group UK, London}
}

@article{roy2026magnetic,
  title={Magnetic-field-resilient high-impedance high-kinetic-inductance superconducting resonators},
  author={Roy, Camille and Frasca, Simone and Scarlino, Pasquale},
  journal={Physical Review Applied},
  volume={25},
  number={1},
  pages={014069},
  year={2026},
  publisher={APS}
}

@article{annabi2024josephson,
  title={Josephson junctions based on ultraclean carbon nanotubes},
  author={Annabi, S and Arrighi, E and Peugeot, A and Riechert, H and Griesmar, J and Watanabe, K and Taniguchi, T and Bretheau, L and Pillet, J-D},
  journal={Physical Review Applied},
  volume={22},
  number={6},
  pages={064035},
  year={2024},
  publisher={APS}
}

@article{biznarova2024intermodulation,
  title={Intermodulation spectroscopy and the nonlinear response of two-level systems in superconducting coplanar-waveguide resonators},
  author={Bizn{\'a}rov{\'a}, Janka and Rivera Hern{\'a}ndez, Juan Carlos and Forchheimer, Daniel and Bylander, Jonas and Haviland, David B and Andersson, Gustav},
  journal={Physical Review Applied},
  volume={22},
  number={1},
  pages={014063},
  year={2024},
  publisher={APS}
}

@article{li2025fast,
  title={Fast recovery of niobium-based superconducting resonators after laser illumination},
  author={Li, Chunzhen and Xu, Yuntao and Wu, Yufeng and Pace, Manuel CC and LaHaye, Matthew D and Senatore, Michael and Tang, Hong X},
  journal={Communications Physics},
  volume={8},
  number={1},
  pages={503},
  year={2025},
  publisher={Nature Publishing Group UK, London}
}

@article{ungerer2023performance,
  title={Performance of high impedance resonators in dirty dielectric environments},
  author={Ungerer, Jann H and Sarmah, Deepankar and Kononov, Artem and Ridderbos, Joost and Haller, Roy and Cheung, Luk Yi and Sch{\"o}nenberger, Christian},
  journal={EPJ Quantum Technology},
  volume={10},
  number={1},
  pages={1--13},
  year={2023},
  publisher={Springer}
}

@article{dhiman2026self,
  title={Self sustained oscillations of a nonlinear optomechanical system in the low excitation regime},
  author={Dhiman, Shivangi and Rubenbauer, Korbinian and Luschmann, Thomas and Marx, Achim and Metelmann, A and Huebl, Hans},
  journal={Nature Communications},
  volume={17},
  number={1},
  pages={4560},
  year={2026},
  publisher={Nature Publishing Group UK, London}
}

@article{zoepfl2023kerr,
  title={Kerr enhanced backaction cooling in magnetomechanics},
  author={Zoepfl, D and Juan, ML and Diaz-Naufal, N and Schneider, CMF and Deeg, LF and Sharafiev, A and Metelmann, A and Kirchmair, G},
  journal={Physical Review Letters},
  volume={130},
  number={3},
  pages={033601},
  year={2023},
  publisher={APS}
}

\end{document}

\maketitle
\tableofcontents

% Requires \usepackage{graphicx,amsmath} in the manuscript preamble.
% Replace the figure filenames with the corresponding exported plots.

\section{DC-SQUID based on highly transparent Josephson junctions}
\label{sec:squid_analysis}

In this section, we describe the calculation of the current-phase relation (CPR), the Josephson potential, and the inductance of the SQUID from the numerical CPR of its two junctions. We neglect the geometric inductance of the SQUID loop.

\subsection{CPRs of the junctions and the SQUID}
\label{sec:squid_cpr}

\begin{figure}[t]
  \centering
  \includegraphics[width=0.99\linewidth]{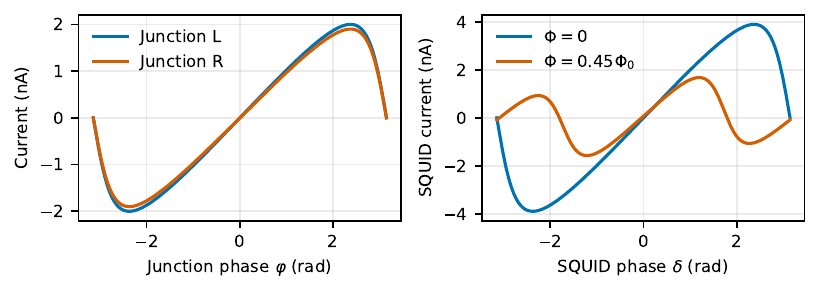}
  \caption{\textbf{a.} Numerical CPRs of the two individual Josephson junctions used as input to the SQUID calculation. \textbf{b.} SQUID CPR calculated from Eq.~\eqref{eq:sup_squid_cpr} at $\Phi=0$ and $\Phi=0.45\Phi_0$.}
  \label{fig:sup_cprs}
\end{figure}

The numerical CPRs $I_L(\varphi)$ and $I_R(\varphi)$ are shown in Fig.~\ref{fig:sup_cprs}.a. These CPRs are numerically calculated using the model presented in Ref.\cite{fatemi2025nonlinearity}, with the junction length, $l=L / \xi^* = 0.4$, the transparencies, $\tau = 0.95$, and the critical current values, $I_\mathrm{c,L} = 2\,\mathrm{nA}$ and $I_\mathrm{c,R} = 0.95\times I_\mathrm{c,L}$.

The SQUID CPR is obtained by imposing the flux-dependent phase difference between the junctions,
\begin{equation}
  I_{\mathrm{sq}}(\delta,\Phi)=
  I_L\!\left(\delta+\pi\frac{\Phi}{\Phi_0}\right)
  +I_R\!\left(\delta-\pi\frac{\Phi}{\Phi_0}\right),
  \label{eq:sup_squid_cpr}
\end{equation}
where $\delta$ is the average junction phase and $\Phi_0$ is the flux quantum. Figure~\ref{fig:sup_cprs}.b compares the resulting CPRs at $\Phi=0$
and $\Phi=0.45\Phi_0$. For non-sinusoidal junction CPRs, the flux-dependent phase shifts modify not only the amplitude but also the shape of the SQUID CPR.

From the knowledge of the SQUID current phase relation and the strength of the current biasing the SQUID $I_\mathrm{zpf}(x=x_\mathrm{sq})$ on can estimate the SQUID phase fluctuations, with:

\begin{equation}
    \varphi_\mathrm{zpf} = \frac{I_\mathrm{zpf}(x=x_\mathrm{sq})}{\frac{\partial I_\mathrm{sq}}{\partial \varphi}_{|\varphi_0}}
\end{equation}

This expression takes into account the fact that the transmission-line resonator is not current biasing the SQUID with its anti-node current $I_\mathrm{zpf}$, but with a fraction of it: $I_\mathrm{zpf}(x=x_\mathrm{sq})$. For the chosen working point at $I_\mathrm{c,L} = 2\, \mathrm{nA}$, $x_\mathrm{sq} / l_\mathrm{r} = 0.7 \%$, and $\Phi = 0$ we obtain $\varphi_\mathrm{zpf} = 0.11 \, \mathrm{rad}$. Since the SQUID is operated in the superconducting state, the phase fluctuations does not lead to any dissipation in the system.

\subsection{SQUID Josephson potential and equilibrium phase}
\label{sec:squid_potential}
\begin{figure}[t]
  \centering
  \includegraphics[width=0.5\linewidth]{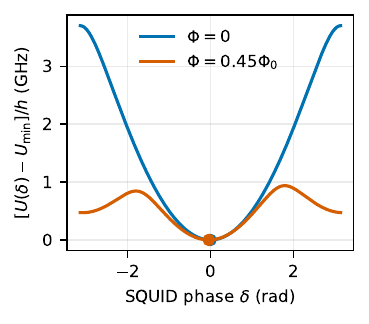}
  \caption{SQUID Josephson potential at $\Phi=0$ and
  $\Phi=0.45\Phi_0$, obtained by integrating the corresponding CPRs. Markers indicate the equilibrium phases $\delta_{\mathrm{eq}}$. Each potential is shifted by an arbitrary additive constant for display.}
  \label{fig:sup_squid_potentials}
\end{figure}

We then derive the SQUID potential which allows us to extract the equilibrium phase which is required to derive the SQUID inductance. The Josephson potential is derived from the SQUID CPR (up to an additive constant) with:
\begin{equation}
  U_{\mathrm{sq}}(\delta,\Phi)=
  \frac{\Phi_0}{2\pi}\int^{\delta} I_{\mathrm{sq}}(\delta',\Phi)\,d\delta'.
  \label{eq:sup_squid_potential}
\end{equation}
For each applied flux, the equilibrium phase $\delta_{\mathrm{eq}}(\Phi)$ is chosen as the global minimum of this periodic potential. Figure~\ref{fig:sup_squid_potentials}
shows the potentials at $\Phi=0$ and $\Phi=0.45\Phi_0$, together with their equilibrium phases.

\subsection{SQUID Josephson inductance}
\label{sec:squid_inductance}
\begin{figure}[t]
  \centering
  \includegraphics[width=0.5\linewidth]{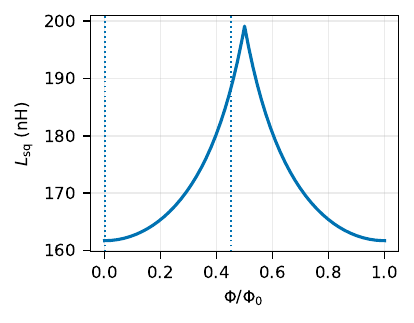}
  \caption{SQUID Josephson inductance evaluated at the flux-dependent equilibrium phase, as calculated from Eq.~\eqref{eq:sup_squid_inductance}.}
  \label{fig:sup_squid_inductance}
\end{figure}

We then evaluate the Josephson inductance at the flux-dependent equilibrium phase:
\begin{equation}
  L_{\mathrm{sq}} (q, \Phi)= \frac{\Phi_0}{2\pi} \left[\left.\frac{\partial I_{\mathrm{sq}}(\delta,q,\Phi)}{\partial\delta} \right|_{\delta_{\mathrm{eq}}(\Phi)}\right]^{-1}.
  \label{eq:sup_squid_inductance}
\end{equation}
Its flux dependence is shown in Fig.~\ref{fig:sup_squid_inductance}. To obtain the 2D map $L_{\mathrm{sq}} (\Phi, I_\mathrm{c,L})$ in Fig.1.d of the main text, we use the fact that at fixed asymmetry between the two junctions, the calculation can be accelerated using
\[
L_{\mathrm{sq}}(\Phi,I) = L_{\mathrm{sq}}(\Phi,I_{\mathrm{ref}})
\frac{I_{\mathrm{ref}}}{I}.
\]

This works because multiplying both CPRs by the same positive factor leaves the equilibrium phase unchanged and scales the Josephson inductance inversely with current.

\subsection{Potential expansion and Kerr nonlinearity}
\label{sec:squid_kerr}
By expanding the SQUID Josephson potential around its equilibrium phase, one can also deduce the higher order coefficients $E_m$. For a nonlinear resonator such as the one considered in this work, one can derive the self-Kerr coefficient $K_{11} = \frac{E_4}{E_2} E'_C$, with $E'_C$ the diluted charging energy of the resonator as defined in the main text.

At each flux, the expansion of the Josephson potential about its equilibrium phase reads:

\begin{equation}
  U_{\mathrm{sq}} (\delta) = U_{\min}+\sum_{m=2}^{\infty}\frac{E_m}{m!}(d\delta)^m,
  \qquad
  E_m=\left.\frac{\partial^m  U_{\mathrm{sq}} (\delta)}{\partial\delta^m} \right|_{\delta_{\mathrm{eq}}}
  \label{eq:sup_squid_expansion}
\end{equation}
with $d\delta=\delta-\delta_{\mathrm{eq}}(\Phi)$.

From this expansion, one obtain the nonlinearity suppression factor $\lambda = \frac{K_\mathrm{11,shortish}} {K_\mathrm{11,short}}  = \frac{E_4}{E_2}$ (as it is defined in the main text).

% we cal also rewrite the Josehpson inductance as:
% =\frac{(\Phi_0/2\pi)^2}{E_2(\Phi)}

To avoid finite-difference derivatives, the SQUID CPR is represented by a
Fourier series,
\begin{equation}
  I_{\mathrm{sq}}(\delta,\Phi)=
  \sum_{n=1}^{N}\left[a_n(\Phi)\cos(n\delta)+b_n(\Phi)\sin(n\delta)\right].
  \label{eq:sup_fourier}
\end{equation}
The coefficients $E_m$ are then obtained by:
\begin{equation}
  E_m(\Phi)=\frac{\Phi_0}{2\pi}
  \left.\frac{\partial^{m-1}I_{\mathrm{sq}}}{\partial\delta^{m-1}}
  \right|_{\delta_{\mathrm{eq}}(\Phi)}.
  \label{eq:sup_em}
\end{equation}

\subsection{Flux sensitivity of the DC-SQUID}
\label{sec:squid_fluxdep}

\begin{figure}[t]
  \centering
  \includegraphics[width=0.6\linewidth]{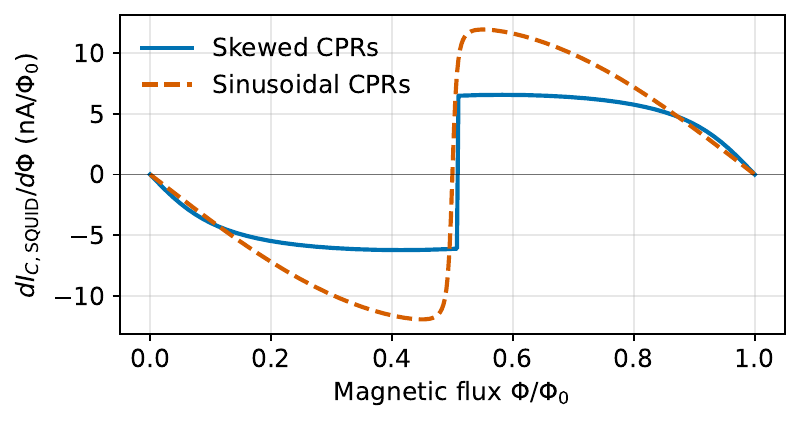}
  \caption{Flux sensitivity $dI_\mathrm{C,squid}/d\Phi$ as a function of the magnetic flux $\Phi$ for a SQUID constituted of two symmetric short junctions with sinusoidal current phase relation, and $I_{c,L} = I_{c,R} =2\, \mathrm{nA}$, and for a SQUID constituted of two junctions with transparency $\tau = 0.95$, reduced $l =L / \xi^* = 0.4$, and critical currents asymmetry : $I_{c,R} = 0.95 \times I_{c,L}$}.
  \label{fig:sup_squid_fluxdep}
\end{figure}

The use of Josephson junctions with non-sinusoidal current-phase relation is also strongly affecting the flux dependence of the critical current of the SQUID. In Fig.\ref{fig:sup_squid_fluxdep} the flux sensitivities $dI_\mathrm{C,squid}/d\Phi$ of a SQUID constituted of two short junctions with sinusoidal current phase relation, and a SQUID constituted of two junctions with $\tau = 0.95$, and $l =L / \xi^* = 0.4$ are presented. At the maximum flux sensitivity (around $\Phi = 0.45 \times \Phi_0$) a reduction close to a factor 2 is observed.

\section{Euler-Lagrange equation of motion}
\label{bourassa_calculation}

\subsection{Mode-shape of linearized circuit}
\label{si_subsec_lagrangian_calc}
% get hamiltonian of circuit + renormalized modeshape
To model the electromagnetic field within the circuit composed of a DC-SQUID embedded in a transmission-line resonator (see Fig.2.a of the main text), we rely on the general method introduced in \cite{bourassa2012josephson}. In the following we highlight the main step of the calculation, knowing that a more in-depth derivation can be found in Ref.\cite{bourassa2012josephson}. The Lagrangian of the total system can be written as:

\begin{equation}
    \mathcal{L} = \mathcal{L}_\mathrm{r} + \mathcal{L}_\mathrm{ports} + \mathcal{L}_\mathrm{sq}
\end{equation}
with $\mathcal{L}_\mathrm{r}$ the lagrangian of the bare resonator, which reads:
\begin{equation}
    \mathcal{L}_\mathrm{r} = \int^{\ell/2}_{-\ell/2} \bigg[  \frac{C'}{2} \dot{\psi^2}(x,t) - \frac{\partial_x \psi(x,t)^2}{2 L'}  \bigg] dx
\end{equation}
where $\psi(x,t) = \int^t_{-\infty} V(x,t)dt$ (flux representation), and $C'$ and $L'$ are the capacitance and the inductance per unit length of the transmission line. These two last quantities determine the characteristic impedance $Z_0 = \sqrt{\frac{L'}{C'}}$, and the fundamental resonance frequency of the resonator $\omega_r = \frac{k}{\sqrt{L'C'}}$, with $k$ the wave-vector of the fundamental mode. $\mathcal{L}_\mathrm{ports}$ is the Lagrangian term coming from the two DC ports which are approximated as capacitance $C_\mathrm{port}$ to ground:
\begin{equation}
    \mathcal{L}_\mathrm{ports} = \frac{C_{\mathrm{port}}}{2}( \dot{\psi^2}(-\ell/2,t) + \dot{\psi^2}(\ell/2,t))
\end{equation}
Finally, $\mathcal{L}_\mathrm{sq}$ is the Lagrangian of the SQUID and reads:

\begin{equation}
    \mathcal{L}_\mathrm{sq} = \frac{C_{\mathrm{sq}}}{2} \dot{\delta^2} + U_{\mathrm{sq}}(\delta)
\end{equation}
Here, the mean phase of the SQUID is also given by $\delta(t) = \psi(x_\mathrm{sq}^+, t) - \psi(x_\mathrm{sq}^-, t)$.

In order to find the modeshapes of the transmission line resonator with the embedded SQUID, one has to first split the total Lagrangian into its linear and nonlinear parts \cite{bourassa2012josephson}: 
\begin{equation}
    \mathcal{L} = \mathcal{L}_\mathrm{L} - U_{\mathrm{NL}}(\delta)
\end{equation}
Where $U_{\mathrm{NL}}(\delta)$ comes from the Josephson energy of the SQUID and reads: 

$U_{\mathrm{NL}}(\delta) = E_{\mathrm{J,sq}} \sum_{n>1} (-1)^{n+1} \frac{(\delta/\phi_0)^{2n}}{(2n)!}$. One then solve the Euler-Lagrange equation of motion for the linear part of the total Lagrangian:
\begin{equation}
    \partial_x\frac{\partial \mathcal{L}_\mathrm{L}}{\partial[\partial_x \psi(x,t)]} + \partial_t\frac{\partial \mathcal{L}_\mathrm{L}}{\partial[\partial_t \psi(x,t)]} - \frac{\partial  \mathcal{L}_\mathrm{L}}{\partial \psi(x,t)}  =0
\label{EL-equation}
\end{equation}
Here, we use the mode decomposition of the resonator field:
\begin{equation}
    \psi (x,t) = \Sigma_m \psi_m(t)u_m(x)
\end{equation}
where $u_m(x)$ is the modeshape of mode $m$, and $\psi_m(t)$ is the time-dependent part oscillating at $\omega_m = k_m \nu$.
Solving the equation of motion \ref{EL-equation} at the DC ports ( $x_\pm \ell/2$) and at the SQUID positions ($x = x_\mathrm{sq}$) leads to the boundary conditions for the resonator field. For the port, the equation \ref{EL-equation} becomes:
\begin{align}
    \ddot{\psi} (-\ell/2,t) - \frac{1}{C_\mathrm{port} L'} \partial_x \psi(x,t)|_{x=-\ell/2} &= 0\\
    \ddot{\psi} (\ell/2,t) - \frac{1}{C_\mathrm{port} L'} \partial_x \psi(x,t)|_{x=\ell/2} &= 0
\label{boundary_1}
\end{align}
In addtion the current continuity at the SQUID location leads to:\\
\begin{equation}
    \frac{1}{L'}\partial_x \psi(x,t)|_{x=x_\mathrm{sq}^+} = \frac{1}{L'} \partial_x \psi(x,t)|_{x=x_\mathrm{sq}^-} = C_\mathrm{sq} \ddot{\delta} + \frac{\delta}{L_\mathrm{J, sq(q, \Phi)}} 
\label{boundary_2}
\end{equation}

One can now solve the equation of motion within the transmission line resonator which takes the form of the standard wave equation ( $\ddot{\psi}(x,t) = \nu^2 \partial_{xx}\psi(x,t)$). We consider the following solutions type:
\begin{equation}
u_0(x) = A
\begin{cases}
\sin[k (x+\ell/2) - \phi^-], & \text{for }  -\ell/2 \le x \le x_\mathrm{sq}^-, \\
B\sin[k(x-\ell/2) + \phi^+],  & \text{for   } x_\mathrm{sq}^+ \le x \le \ell/2.
\end{cases}
\end{equation}
Where only consider the fundamental mode. $\phi^+$ and $\phi^-$ are obtained from equation \ref{boundary_1} and are:
\begin{equation}
\phi^+ = \phi^- =  \arctan(\frac{C'}{kC_\mathrm{port}}).    
\end{equation}
 
The matching parameter $B$ is given by the first equality in the equation \ref{boundary_2}, and reads:
\begin{equation}
B = \frac{ \cos \big[ k(x_\mathrm{sq} + \ell/2) - \phi^- \big] }{\cos \big[ k(x_\mathrm{sq} - \ell/2) + \phi^+ \big] }.    
\end{equation}

The wavevector $k$ of the fundamental mode can be found from the second equality of the equation \ref{boundary_2}. There is no analytical expression for $k$ but only the following transcendaatal equation, which is solved numerically:
\begin{equation}
k \ell  = \bigg( \frac{L' \ell}{ L_\mathrm{J,sq}} - \frac{k^2 \ell C_\mathrm{sq}}{C'} \bigg) 
\bigg( \tan \big( k (x_\mathrm{sq} - \ell/2) + \phi^+ \big) - \tan \big( k (x_\mathrm{sq} + \ell/2) - \phi^- \big) \bigg).    
\end{equation}
And the last parameter, $A$ is found from the normalization condition \cite{bourassa2012josephson}:

\begin{align}
    \langle u^2 \rangle & \equiv C' \int_{-\ell/2}^{+\ell/2} u^2(x)dx + C_\mathrm{port} \Big[u^2(-\ell/2) + u^2(\ell/2) \Big] + C_\mathrm{sq} \Delta u^2 \\
    & \simeq C' \int_{-\ell/2}^{+\ell/2} u^2(x)dx + C_\mathrm{sq} \Delta u^2
    \\
    & = C_\Sigma  = C' \ell + C_\mathrm{sq} \simeq C' \ell 
\end{align}

Where we noted $\Delta u = u(x_\mathrm{sq}^+) - u(x_\mathrm{sq}^-)$. Because the ends of the resonator correspond to voltage nodes, one has $u^2(-\ell/2) \simeq u^2(\ell/2) \simeq 0$. One also neglects the contribution of $C_\mathrm{sq}$ to the total capacitance $C_\Sigma$.   The parameter $\Delta u$ is the phase bias of the SQUID and it is directly visible in the modeshape profile (see Fig. 2 of the main text). We have now obtained the modeshape of the fundamental mode of the linearized transmission line resonator.

$\Delta u$ rescales all important parameters describing the dynamics of the circuit.

\subsection{Critical photon number}
\label{si_subsec_criticalnumber}
In the main text, one defines the critical photon number $n_\mathrm{crit}$ as the number of photon for which the resonator mode's current exceed the critical current of the SQUID:

\begin{align}
    I_\mathrm{mode}(x_\mathrm{sq}) = \sqrt{n_\mathrm{crit}}I_\mathrm{zpf}(x_\mathrm{sq}) &= I_\mathrm{c,sq}(q, \Phi)\\
    n_\mathrm{crit} &= \frac{I_\mathrm{c,sq}(q, \Phi)^2}{I_{\mathrm{zpf}}(x_\mathrm{sq})^2}
\end{align}

We therefore need to calculate the current distribution of the fundamental mode.
$$
I(x, t) =  \frac{-1}{L'} \frac{\partial \Psi (x,t)}{\partial x}   =  \frac{-\Psi(t)}{L'} \frac{\partial u (x)}{\partial x}
$$
with $ \Psi (x,t) = \Psi(t) u(x) $, and $\Psi(t) = \Psi_0 \cos(\omega_\mathrm{r} t)$

For $-\ell/2< x < x_\mathrm{sq}$: 
$$ I(x,t) = \frac{-k A \Psi_0}{L'}  \cos \big(k(x+\ell/2) - \phi^- \big)  \cos(\omega_r t) $$

For $x_\mathrm{sq} < x < \ell/2 $: 
$$ I(x,t) = \frac{-k A B \Psi_0}{L'}  \cos \big(k(x-\ell/2) + \phi^+ \big)   \cos(\omega_r t) $$

From which, we obtain:
\begin{equation}
    I_\mathrm{zpf} (x=x_\mathrm{sq}) = \frac{-k A \Psi_0}{L'}  \cos \big(k(x_\mathrm{sq}+\ell/2) - \phi^- \big)
\end{equation}

We need to calculate $\Psi_0$, which is equivalent to calculate the amplitude of the current associated to a single photon in the mode u(x). For this, we consider the moment where the total energy of this photon is stored in its magnetic parts (ie: $t_{\mathrm{mag}}$ such that $\Psi(t) = \Psi_0 \cos (\omega_r t_{\mathrm{mag}} + \phi) = \Psi_0$. At the time $t = t_{\mathrm{mag}}$, we can write:

$$
\int_{-\ell/2}^{+\ell/2} \frac{L' I^2(x, t=t_{\mathrm{mag}})}{2} dx = \hbar \omega_{r}
$$

$$
\int_{-\ell/2}^{+\ell/2} \frac{\Psi_0^2}{2 L'}   \frac{\partial u(x)}{\partial x} dx = \hbar \omega_{r}
$$

This lead to :
 $$
 \Psi_0 = \sqrt{\frac{2 \hbar \omega_r L'}{k^2 A^2 (C_1 + C_2)}}
 $$
 
 with:
\begin{center}
\begin{align*}
    C_1 & = \frac{x_\mathrm{sq} + \ell/2}{2} + \frac{\sin \big( 2k (x_\mathrm{sq} + \ell/2) - 2\phi^- \big)     +    \sin \big( 2 \phi^{-} \big)          }{4k} \\    
    C_2 & = \frac{B^2(\ell/2 - x_\mathrm{sq})}{2} + \frac{B^2}{4k}   \bigg(   \sin \big(2 \phi^{+} \big)     -    \sin \big(   2k(x_\mathrm{sq}-\ell/2)  + 2\phi^{+}   \big)        \bigg)         
\end{align*}      
\end{center}

\subsection{Suppressed self-Kerr nonlinearity}
\label{si_subsec_k11}
\begin{figure}[!ht]
\begin{center}
\includegraphics[width=0.55\textwidth]{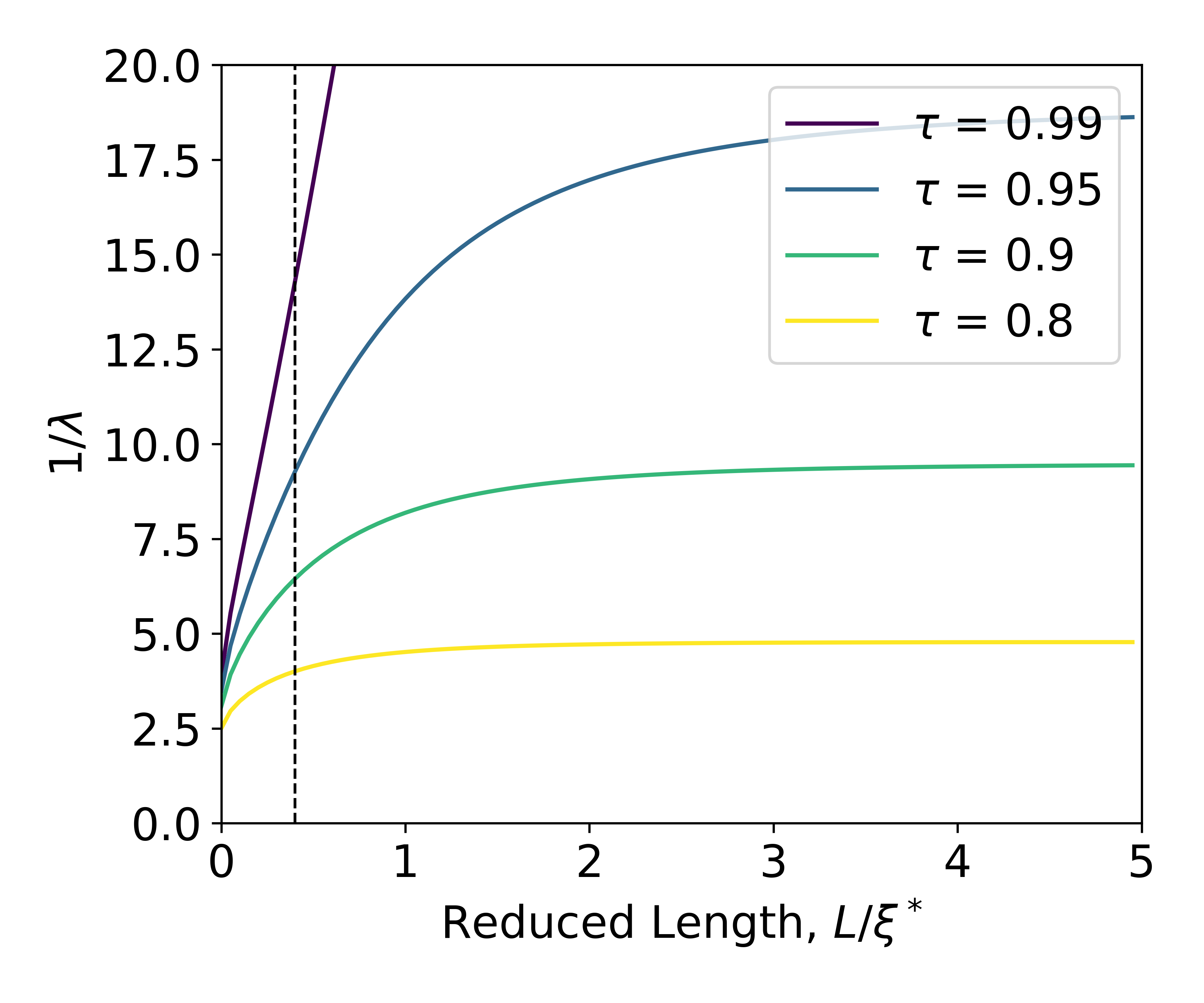}
\caption{  \textbf{Suppression of the nonlinearity for a highly transparent junction and beyond the short junction model}.
Inverse of the nonlinearity reduction factor ($1/\lambda$) of a SNS Josephson junctions as a function of the reduced length $L/\xi^*$ for different transparency values $\tau$. The dotted line corresponds to $l = L/\xi^* = 0.4$. }
\label{fig_si_anharmonicity}
\end{center}
\end{figure}

To derive the self-Kerr nonlinearity $K_{11}$, the nonlinear contribution of the Josephson inductance must be reintroduced into the circuit Hamiltonian. This calculation is carried out in detail in \cite{bourassa2012josephson}, where the authors obtain:
\begin{equation}
    \hbar K_{11,\mathrm{short JJ}} = \frac{e^2}{2\tilde{C}} \eta_\mathrm{l},
\end{equation}
Where $\eta_\mathrm{l} = \frac{\tilde{L}}{L_\mathrm{sq}}$ is the inductive participation ratio of the SQUID, and $\tilde{C}$ and $\tilde{L}$ are the effective resonator total capacitance and inductance. They are defined as: $\tilde{C} = C_\Sigma / \Delta u^2$ and $\tilde{L} = L \Delta u^2$. In Ref. \cite{bourassa2012josephson}, these notation are introduced to avoid explicit dependence on $\Delta u$ in the expression of the circuit Hamiltonian. The self-Kerr coefficient can be interpreted as the transmon anharmonicity diluted by the inductive participation ratio, which quantifies the fraction of the nonlinearity retained by the mode.  Moreover, the SNS Josephson junctions considered here are highly transparent and operate in the so-called "shortish" regime which is defined by a reduced length $l= L/\xi^* \sim 1$ \cite{fatemi2025nonlinearity}. Here $L$ is the length of the junction, and $\xi^*$ is the induced superconducting coherence length in the nanotube. As shown in \cite{fatemi2025nonlinearity}, this type of junction will further reduce the self-Kerr coefficient. In Fig. \ref{fig_si_anharmonicity} the inverse of the nonlinearity reduction factor $ \frac{1}{\lambda} = \frac{K_{11, \mathrm{short}}}{K_{11, \mathrm{shortish}}}$ as a function of $L/\xi^*$ is shown for different transparency values. The chosen device parameters (see Supplementary Note \ref{si_sec_DeviceParameters}) lead to the reduced junction length $l \simeq 0.4$ and the transparency $\tau = 0.95$. For these values, the nonlinearity reduction factor is $\lambda = K_{11, \mathrm{shortish}} / K_{11, \mathrm{short}} \simeq 0.11$.

\section{Device parameters estimation}
\label{si_sec_DeviceParameters}
\subsection{Mechanical parameters}
\label{si_subsec_mechanicalParam}

For the device parameters related to the mechanical degree of freedom, we based our estimations on Ref.\cite{noury2019layering}. 
\paragraph{Mechanical resonance frequency, $\mathbf{\omega_\mathrm{m}}$:}
In their work, the authors use a $1.1\, \mu$m-long nanotube, with a diameter of $d=3\,$nm, and they obtain a minimum resonance frequency of $29 \,$MHz. In the present work we consider, a $1\, \mathrm{\mu m}$-long nanotube with also a diameter of $d=3\,$nm. In the bending regime (ie: low tension in the nanotube), the bending mode resonance frequency is proportional to $\propto 1/l_\mathrm{CNT}^2$, form which we can extract a resonance of our $1\, \mu$m-long nanotube to be $\omega_\mathrm{m} = 2 \pi \times  35\,\mathrm{MHz}$.

\paragraph{Zero-point fluctuation motion, $\mathbf{x_\mathrm{zpf}}$:}
The effective mass of the mechanical resonator reads: $m_\mathrm{eff} = 0.735 \times\rho_\mathrm{2D} \pi d l_\mathrm{CNT}$, where the prefactor of $0.735$ comes from the modeshape in the bending regime ($f(x) = \frac{1}{2}(1-\cos(\frac{2 \pi x }{l_\mathrm{CNT}}))$), and $\rho_\mathrm{2D} = 0.769 \times 10^{-6}\, \mathrm{kg.m^{-2}}$ is the graphene sheet density. This leads to $x_\mathrm{zpf} = \sqrt{\frac{\hbar}{2 m_\mathrm{eff} \omega_\mathrm{m}}} \simeq 6.7 \, \mathrm{pm}$

\paragraph{Quality factor, Q:}
We assume a quality factor of $Q=2\times10^6$, corresponding to a relaxation rate of $\Gamma / 2 \pi = 17\, \mathrm{Hz}$. Quality factors of this magnitude have been reported for carbon nanotube resonators in several experiments \cite{moser2014nanotube,urgell2020cooling}.

\subsection{Superconductivity parameters}
\label{si_subsec_scParam}

In Fig.3.a and Fig.3.c of the main text, the chosen in-plane magnetic field is $B_\parallel = 1 \, \mathrm{T}$. As measured in Ref. \cite{schneider2012coupling}, such high in-plane magnetic field can lead to a reduction of the supercurrent by a factor of about 10. Therefore, we choose a maximal single junction supercurrent of $I_\mathrm{c}=2\, \mathrm{nA}$. This is more than 10 times smaller than experimentally reached $I_c$ values \cite{kaikkonen2020suspended, schneider2012coupling} scaled to $1\, \mu$m long junctions.

\subsection{Circuit parameters}
\label{si_subsec_circuitParam}
We consider an impedance of $Z_0 = 1\, \mathrm{k\Omega}$, and a resonance frequency of the bare resonator of $\omega_\mathrm{r} = 2 \pi \times 2.4\, \mathrm{GHz}$, which correspond to a $3.5\, \mathrm{mm}$-long transmission line resonator. The capacitance of the RF-filters at the two ports are set to $C_\mathrm{port} = 10 \, \mathrm{pF}$ which is a standard value for on-chip interdigitated capacitance, and it ensures a good grounding in the gigahertz range.

\subsection{Relaxation rate, \texorpdfstring{$\kappa$}{kappa}:}
\label{si_subsec_relaxation}
For the resonator relaxation rate we took $\kappa = 100\,$kHz as a conservative estimation. Indeed, this corresponds to a quality of factor $Q=24\times10^3$ which is commonly reached. Here, we consider three possible limitations of the relaxation rate $\kappa$, which are the RF leakage through the two double LC filters at the ends of the resonator, the thermally activated phase slip in the SQUID, and the SQUID inductance fluctuations induced by charge noise. 

\paragraph{Leakage through double LC filters}
In the following, we estimate the required filter transmission needed to reach $\kappa = 100\,$kHz. We assume that the transmission through the double LC filters is the main source of dissipation and fully accounts for $\kappa/2\pi=100\,\mathrm{kHz}$. We denote \(T=|S_{21}(f_0)|^2\) the fraction of incident power transmitted through one filter at the resonance frequency $f_0 = 2.4\,$GHz. Each filter reflects a fraction $1-T$ of the incident power. Therefore, during one cycle, the fraction of the initially stored energy $U$ that escapes through the two filters is:
\[
\frac{\Delta U_{\mathrm{filter}}}{U}
=1-(1-T)^2
=2T-T^2
\simeq 2T,
\]
where we assumed $T\ll 1$. Substituting this expression into the definition of the external quality factor gives:
\[
Q_{\mathrm{filter}} = 2\pi \frac{\mathrm{ Stored\,energy}}{\mathrm{ Energy\,escaping\,per\,cycle}} \simeq\frac{2\pi U}{\Delta U_{\mathrm{filter}}} = \frac{\pi}{T}.
\]

For $Q_{\mathrm{filter}} = 24\times10^3$, we get $T = 1.309\times10^{-4} \simeq -38.8~\mathrm{dB}$. 

Double LC-filters commonly reach an attenuation alarger than 50dB. For instance, in Ref.\cite{viennot2018phonon} the authors reach an attenuation of 52dB at 4.2 GHz, or in Ref.\cite{splitthoff2024gate}, the authors show in Fig. 6, attenuations of 50 dB starting from 2.0-2.5 GHz by using a fifth-order Chebyshev LC filter.  We therefore take as a conservative estimation of the relaxation rate $\kappa = 100\,$kHz.

\paragraph{Thermally activated phase slip}
Another possible source of relaxation of the electromagnetic resonator are thermally activated phase slips within the SQUID. From the Kramers theory, the thermally activated escape rate is given by:
\begin{equation}
    \Gamma_\mathrm{TA} = \omega_r \exp{(\frac{-\Delta U}{k_\mathrm{B}T})}
\end{equation}
where $\Delta U$ is the energy barrier. In the case of a SQUID based on non-sinusoidal junctions, $\Delta U$ is not directly given by the Josephson energy. From the Fig.\ref{fig:sup_squid_potentials} we can extract $\Delta U / h \simeq 3.8\, \mathrm{GHz}$. One can then deduce an upper-bound on the relaxation rate induced by the thermal activation of $\kappa_\mathrm{TA} / 2 \pi = \Gamma_\mathrm{TA}  / 2 \pi = \frac{\omega_r}{2\pi} \exp{(\frac{-\Delta U}{k_\mathrm{B}T})} = 27.8 \,\mathrm{Hz}$. The relaxation time of the resonator is therefore not limited by thermally activated phase slip.

\paragraph{Charge noise}
The third considered contribution to the resonator relaxation rate, are the SQUID inductance fluctuations due to environmental charge noise. Charge noise is delicate to quantify for the proposed platform but one can estimate it by comparing with other carbon nanotube quantum dots platforms in which a charge-noise estimation is reported.
In Z. V. Penfold-Fitch, et al., PR Apllied (2017) the authors extract rms charge-detuning fluctuations of approximately \(2.5\,\mu\mathrm{eV}\) for a nanotube in direct contact with the thermal $SiO_2$ of the substrate. In T. Cubaynes, et al., NPJQI (2019), a charge noise of \(34\,\mu\mathrm{eV}\) was obtained but for a nanotube in direct contact with the $Al_2O_3$ oxide of the bottom gates. More recently, in B. Neukelmance, et al., Nature Communication (2025), the authors derive a microscopic model reproducing their experimental observations using fluctuations of approximately \(1\,\mu\mathrm{eV}\). In the latter experiment, the nanotube is suspended about 200 nm above an array of separate bottom gates providing a partial electrostatic screening of the underlying $SiO_2$. This last device is the closest to our geometry.

Although these measurements and estimates concern different devices and charge-noise observables, they provide useful benchmarks for the expected electrostatic noise environment. Considering these results and the favorable geometry of our device, we regard rms dot-level fluctuations of order \(1\,\mu\mathrm{eV}\) as a plausible assumption, while acknowledging that the actual noise amplitude remains device dependent.

From this assumption, we can then estimate the corresponding resonator-frequency fluctuations. From the COMSOL electrostatic simulation and the zero-point modulation of $z_\mathrm{zpf} = 6.7\, \mathrm{pm}$, one finds that the mechanical zero-point displacement induces a dot-level energy modulation of \(41\,\mu\mathrm{eV}\). The rms frequency fluctuations induced by charge noise $\sigma_{\omega_r}$ can therefore be expressed as:

\[
\sigma_{\omega_r}
=
g_{\mathrm{charge}} \frac{\sigma_{\varepsilon}}{\delta\varepsilon_{\mathrm{zpf}}},
\]

where \(\sigma_{\varepsilon}\) is the rms dot-level noise amplitude and \(\delta\varepsilon_{\mathrm{zpf}}=41\,\mu\mathrm{eV}\). For a charge-mediated coupling of \(g_{\mathrm{charge}}/2\pi=741\,\mathrm{kHz}\) (chosen working point) and an rms dot-level noise of \( \sigma_{\varepsilon} = 1\,\mu\mathrm{eV}\), one obtains rms resonator-frequency fluctuations of approximately \(18\,\mathrm{kHz}\), below the intrinsic resonator linewidth \(\kappa/2\pi=100\,\mathrm{kHz}\) assumed in our Schrödinger-cat generation protocol. 

From the three above contributions, we consider \(\kappa/2\pi=100\,\mathrm{kHz}\) as a conservative estimation.

\section{Charge-mediated coupling:}
\label{si_sec_chargecoupling}

To obtain an estimation of the charge-mediated coupling strength for realistic device parameters (see Fig3 of the main text), we independently calculate the different factors of the following expression:

\begin{equation}
    g_\mathrm{charge} = \frac{\partial \omega_r}{\partial I_c}       \frac{\partial I_c}{\partial V_\mathrm{dot}}     \frac{\partial  V_\mathrm{dot}}{\partial x} x_\mathrm{zpf}
\end{equation}

The first term ($ \frac{\partial \omega_r}{\partial I_c}$) is computed considering the model described in section \ref{bourassa_calculation}. The second term ($\frac{\partial I_c}{\partial V_\mathrm{dot}}$) is derived from the epxression of the supercurrent derived by C. W. J. Beenaker \cite{beenakker1992resonant} in the case of resonant tunneling:

\begin{equation}
    I_c(V_\mathrm{dot}) = I_{\mathrm{c,max}} \bigg( 1 - \sqrt{1- T_\mathrm{BW}(V_\mathrm{dot})}  \bigg),\hspace{0.5cm} \mathrm{with:\, \, \,} T_\mathrm{BW}(V_\mathrm{dot}) = \frac{\Gamma_1 \Gamma_2}{(eV_\mathrm{dot})^2 + \frac{\Gamma^2}{4}} 
\end{equation}

We used $I_{\mathrm{c,max}} = 2 \, \mathrm{nA}$, $\Gamma_1 = 180\,\mathrm{GHz}$, $\Gamma_2 = 200\,\mathrm{GHz}$, which have to satisfy $ \Gamma_1 + \Gamma_2 \gg \Delta $. For a typical Niobium or a Molybdenum-Rhenium induced superconducting gap of $\Delta = 200\,\mathrm{\mu eV} \simeq 48.3\, \mathrm{GHz}$ this condition is satisfied. The maximum of the derivate $\frac{\partial I_c}{\partial V_\mathrm{dot}}$ is then taken in the calculation of the $g_\mathrm{charge}$. The third term ($\frac{\partial  V_\mathrm{dot}}{\partial x}$) is estimated by performing finite element simulation (COMSOL) of the considered circuit. For a $1\, \mathrm{\mu m}$-long nanotube, $200\,$nm above a $800\,$nm-wide gate electrode, one obtain $\frac{\partial  V_\mathrm{dot}}{\partial x} = 6.1\, \mathrm{mV/nm}$. For zero-point fluctuation motion we take $x_\mathrm{zpf} = 6.7 \, \mathrm{pm}$ (see section \ref{si_subsec_mechanicalParam}).

%In Fig.\ref{fig_si_chargecoupling}, $\frac{\partial I_c}{\partial V_\mathrm{dot}}$ as a function of $V_\mathrm{dot}$ is presented.

% WIP: add plot of dIc/dVdot
%\begin{figure}[!ht]
%\begin{center}
%\includegraphics[width=0.55\textwidth]{Figures_SI/Anharmonicity_vs_Transparency.png}
%\caption{\textbf{...}.
%}
%\label{fig_si_chargecoupling}
%\end{center}
%\end{figure}

% old formulation: 
%T_\mathrm{BW}(q) = \frac{\Gamma_1 \Gamma_2}{E_c^2 \Big[q/e - (N+\frac{1}{2}) \Big]^2 + \frac{\Gamma^2}{4}}

% For this calculation it is simpler to work with $V_\mathrm{dot}$ instead of the charge $q$, where we just replace $q = C_\Sigma V_\mathrm{dot}$

\section{Schrödinger cat state protocol}
\label{si_sec_catstate}

\subsection{Ground state cooling of the mechanical resonator}
\label{si_subsec_GScooling}
The simulation results presented in Fig. 5 assume that the mechanical resonator is initially prepared in its ground state. One way to perform this cooling preparation step is to perform a resolved-sideband cooling procedure such as the one used in Ref.\cite{teufel2011sideband}. This could be implemented using the same microwave resonator, by applying a cooling tone red-detuned from the transmission-line resonator resonance by one mechanical frequency. With the parameters considered in our work, \(\omega_{\mathrm m}/2\pi=35\,\mathrm{MHz}\) and \(\kappa/2\pi=100\,\mathrm{kHz}\), the system operates deeply in the resolved-sideband regime. 

The steady-state mechanical occupation when applying the cooling tone is estimated from Eq.(2) of [J. D. Teufel, et al., Nature 475, 359–363 (2011)]:
\begin{equation}
\bar n_\mathrm{m,0} =
\bar n_{\mathrm{m,th}}
\frac{\gamma_{\mathrm m}}{\kappa}
\frac{4g^2+\kappa^2}{4g^2+\kappa\gamma_{\mathrm m}}
+
n_\mathrm{r,th}\frac{4g^2}{4g^2+\kappa\gamma_{\mathrm m}},
\qquad
g=g_0\sqrt{n_{\mathrm{drive}}},
\end{equation}
where $n_\mathrm{r,th}$ is the thermal transmission-line resonator occupation and $n_{\mathrm{drive}}$ is the coherent intra-resonator occupation induced by the cooling pump. Using $g_0/2\pi=741\,\mathrm{kHz}$,
$\gamma_{\mathrm m}/2\pi=17\,\mathrm{Hz}$,
$\kappa/2\pi=100\,\mathrm{kHz}$,
$\bar n_{\mathrm{m,th}}=5.4$, $n_\mathrm{r,th}=10^{-5}$, and
$n_{\mathrm{drive}}=10^{-4}$, we obtain
$g/2\pi=7.41\,\mathrm{kHz}$ and
\begin{equation}
\bar n_\mathrm{m,0} \simeq 0.04.
\end{equation}
Thus, within this cooling model, an intra-resonator cooling-pump occupation of only $10^{-4}$ photons would reduce the mechanical occupation to approximately $\bar n_\mathrm{m,0} \simeq 0.04$.

\subsection{Lindblad master equation}
\label{si_subsec_lindblad}
To obtain the evolution of the Wigner function of the mechanical resonator using the reservoir engineering protocol proposed in Ref.\cite{hauer2023nonlinear}, we numerically simulate the Lindblad master equation of the full system:

\begin{equation}
    \dot{\rho} = -\frac{i}{\hbar} \big[H,\rho \big] + \kappa L[a] + \Gamma(n_\mathrm{m} + 1) L[b] + \Gamma n_\mathrm{m} L[b^\dagger]
\end{equation}
where $L[c] = c \rho c^\dagger - \frac{1}{2} \big\{c^\dagger c , \rho \big\}$is the Lindblad superoperator. 

The optomechanical hamiltonian in the rotating frame of the pump drive reads: 

\begin{equation}
    H = -\hbar \Delta a^\dagger a + \hbar \omega_\mathrm{m} b^\dagger b + \hbar g_0 a^\dagger a ( b^\dagger + b) + \hbar (g_1^*a + g_1a^\dagger)(b^\dagger + b) + H_\mathrm{K} + H_\mathrm{d}
\end{equation}
with:
\begin{equation}
    H_\mathrm{K} = \hbar K_{11} \Big[ a^\dagger a + \alpha(a + a^\dagger) + \alpha^2 \Big]^2
\end{equation}
and:
\begin{equation}
    H_\mathrm{d} = \epsilon_\mathrm{d} a^\dagger e^{i \Delta_\mathrm{p}t} + \epsilon_\mathrm{d}^* a e^{-i \Delta_\mathrm{p}t}.
\end{equation}

To separate the classical pump field from the quantum fluctuations of the resonator field, here we displaced the resonator mode by its steady-state coherent amplitude, $\alpha = \epsilon_\mathrm{p}/(\Delta + i\kappa/2)$. This transformation separates the pump-induced linear interaction, with coupling strength $g_1 = \alpha g_0$, from the residual nonlinear three-wave mixing terms. We used the notations: $\Delta = \omega_\mathrm{p} - \omega_\mathrm{c}$, $\Delta_\mathrm{p} = \omega_\mathrm{p} - \omega_\mathrm{d}$. In the maximum efficiency driving conditions, we have: $\Delta = \Delta_\mathrm{p} = - 2\omega_\mathrm{m}$.

%\subsection{Parameter of the numerical simulation}
%\label{si_subsec_paramqutip}
%The system parameters used for the simulation of the Wigner function in Fig.\ref{fig:5} of the main text, are based on the working point:$I_c = 2\, \mathrm{nA}$, $\Phi / \Phi_0= 0.2 $, and $x_\mathrm{sq}/L = 0.01$. At this working point, one obtain: $g_0/ 2 \pi = 856\,\mathrm{kHz}$, $n_\mathrm{crit} = 10.7$, and $K_{11} / 2 \pi = 37\, \mathrm{kHz}$.

%We considered a temperature bath of $T = 10\, \mathrm{mK}$, which leads to $n_\mathrm{m} = 5.4$ ($\omega_\mathrm{m} / 2 \pi = 35\, \mathrm{MHz}$), and $n_\mathrm{r} \simeq 0$ ($\omega_\mathrm{r} / 2 \pi = 2.4\, \mathrm{GHz}$). $\kappa / 2 \pi$ was set to $100\,\mathrm{kHz}$. For the mechanical resonator, we assume a quality factor of $Q=2\times10^6$, corresponding to a relaxation rate of $\Gamma / 2 \pi = 17\, \mathrm{Hz}$. Quality factors of this magnitude have been reported for carbon nanotube resonators in several experiments \cite{moser2014nanotube,urgell2020cooling}. The two driving amplitudes $\epsilon_\mathrm{d}$ and $\epsilon_\mathrm{p}$ are indirectly defined by the parameter $\alpha = 0.39$, and $\beta = 3$.

%
%\subsection{Kerr-shift in the pump drive frame}
%\label{si_subsec_KerrShift}
%in the frame diaplaced by $\alpha$, taking the difference gives
%\[ \langle m+1|H_K|m+1\rangle-\langle m|H_K|m\rangle = \hbar K_{11}(m+1+4n_{\rm pump}). \]
%

\bibliographystyle{unsrt}
\bibliography{biblio}